\documentclass[11pt]{article}
\usepackage[a4paper,margin=1in]{geometry}
\usepackage[T1]{fontenc}
\usepackage{lmodern}
\usepackage{amsmath,amssymb,amsthm}
\usepackage{booktabs}
\usepackage{graphicx}
\usepackage[round,authoryear]{natbib}
\setcitestyle{aysep={}}
\usepackage[colorlinks=true,linkcolor=blue,citecolor=blue,urlcolor=blue]{hyperref}
\newtheorem{theorem}{Theorem}[section]
\newtheorem{proposition}[theorem]{Proposition}
\newtheorem{lemma}[theorem]{Lemma}
\newtheorem{corollary}[theorem]{Corollary}
\theoremstyle{definition}
\newtheorem{remark}[theorem]{Remark}
\newtheorem{question}[theorem]{Question}
\newtheorem{example}[theorem]{Example}
\newcommand{\email}[1]{\texttt{#1}}
\newenvironment{keywords}{\par\medskip\noindent\textbf{Keywords}\quad}{\par}
\newenvironment{MSCcodes}{\par\smallskip\noindent\textbf{Mathematics Subject Classification}\quad}{\par}
\date{1 December 2026}

\newcommand{\R}{\mathbb{R}}
\newcommand{\T}{\mathbb{T}}
\newcommand{\1}{\mathbf{1}}
\newcommand{\Id}{\mathrm{Id}}
\newcommand{\wt}{\widetilde}
\newcommand{\bv}{\boldsymbol{v}}
\newcommand{\bw}{\boldsymbol{w}}
\newcommand{\ind}{\mathbf{1}}

\title{The critical transaction cost in market impact games: a proof for convex decay kernels, and counterexamples}
\author{Akash Deep\thanks{Department of Mathematics and Statistics, Texas Tech University, Lubbock, TX 79409, USA (\email{akash.deep@ttu.edu}). Corresponding author.}
\and Svetlozar T. Rachev\thanks{Department of Mathematics and Statistics, Texas Tech University, Lubbock, TX 79409, USA (\email{zari.rachev@ttu.edu}).}}

\begin{document}
\maketitle

\begin{abstract}
We study critical quadratic transaction costs in discrete-time market impact games with transient price impact. Equilibrium strategies are linear combinations of two basis vectors, one for the common part of the traders' inventories and one for their differences, and for small costs these vectors can contain trades of opposite signs. For nonnegative, convex, nonincreasing, nonconstant decay kernels we prove that both vectors are nonnegative on arbitrary trading grids at and above universal cost levels, which settles conjectures of Schied and Zhang and of Luo and Schied for such kernels. If the kernel is continuous at the origin, the levels are sharp: below them, negative components appear on grids with a sufficiently short first or last step. The result for the common-inventory vector allows several traders and a common risk aversion with a convex variance function. For the other vector a backward recursion needs only monotone decay and a nondecreasing variance function, and it gives the exact level of a fixed grid when the last step is binding. Rational counterexamples show that positive definiteness alone does not ensure nonnegativity, and that monotonicity alone does not suffice for the common-inventory vector. We characterise when nonnegative basis vectors produce one-directional individual trades and exhibit buy-backs above the universal level. The proof applies the second-difference operator of the grid and a nonnegative null-vector argument. Exact-arithmetic checks and a documented Lean formalisation support specified parts of the analysis; analytic inputs and the limits of the verification are stated separately.
\end{abstract}



\section{Introduction}

A trader who sells a large position pushes the price down, and the effect fades only gradually. In the linear propagator model, a trade of size $\xi$ at time $s$ shifts the price at a later time $t$ by $-G(t-s)\xi$, where the \emph{decay kernel} $G$ describes how the impact fades. Sch\"oneborn \citeyearpar{Schoeneborn} observed that when two such traders compete, the Nash equilibrium can be wildly oscillatory: each trader sells, buys back, and sells again. Schied and Zhang \citeyearpar{SZ} analysed this ``hot-potato game'' on a discrete time grid, for general positive definite kernels, and with additional quadratic transaction costs $\theta\xi^2$ per trade. They showed that the unique equilibrium is spanned by two deterministic vectors $\bv$ and $\bw$: a trader with inventory $X_i$ trades $\bar X\bv+(X_i-\bar X)\bw$, where $\bar X$ is the average inventory. They also showed that transaction costs damp the oscillations. Their main result \citep[Theorem 2.7]{SZ} identifies a critical level $\theta^*=G(0)/4$: for equidistant grids and continuous, strictly positive, log-convex $G$, all components of $\bw$ are nonnegative for every grid size and horizon if and only if $\theta\ge\theta^*$, and for $G(t)=\lambda e^{-\rho t}+\gamma$ the same holds for $\bv$.

The authors then write \citep[Remark 2.12]{SZ}: ``we conjecture that the equivalence between the conditions (a), (b), and (c) in Theorem 2.7 remains true for all positive definite decay kernels. Our current proofs, however, cannot be extended beyond our stated conditions.'' Their proof for $\bw$ rests on the Kaluza sign criterion for reciprocal power series, which they apply under log-convexity and on an equidistant grid; their proof for $\bv$ uses the theory of $M$-matrices, applied to a matrix whose inverse is explicit only for exponential kernels.

Luo and Schied \citeyearpar{LS} extended the model to $n$ traders with a common risk aversion $\gamma$. For the equidistant grid of $[0,1]$ with $N$ steps they write $\theta_v(n,N,\gamma)$ for the level of $\theta$ at which the smallest component of $\bv$ becomes nonnegative, and $\theta_w(N,\gamma)$ for the corresponding level of $\bw$. On the basis of simulations with $G(t)=e^{-t}$ and a Bachelier price they conjectured \citep[equations (11) and (12)]{LS} that
\[
\sup_{N,\gamma}\theta_v(n,N,\gamma)=\frac{n-1}{4}\qquad\text{and}\qquad\sup_{N,\gamma}\theta_w(N,\gamma)=\frac14 ,
\]
and they call the apparent independence of the first level from $\gamma$ ``highly surprising''.

\paragraph{Results.} The main results combine into the following statement; the matrices and the vectors $\bv$ and $\bw$ are defined in Section~\ref{sec:results}.

\begin{theorem}\label{thm:main}
Let the decay kernel $G:[0,\infty)\to[0,\infty)$ be convex, nonincreasing, nonconstant and continuous at $0$, let the variance function $\varphi$ of the unaffected price, which is nonnegative and nondecreasing (Section~\ref{sec:results}), be convex and continuous (as in the Bachelier model), let $\gamma\ge0$ and $n\ge2$, and put $\theta^*_v=(n-1)G(0)/4$ and $\theta^*_w=G(0)/4$.
\begin{enumerate}
\item[\rm(a)] If $\theta\ge\theta^*_v$, all components of $\bv$ are nonnegative on every time grid. If $\theta<\theta^*_v$, there is a $\delta>0$, depending only on $\theta$, $n$ and $G$, such that $\bv$ has a negative component on every time grid with $t_1-t_0<\delta$.
\item[\rm(b)] If $\theta\ge\theta^*_w$, all components of $\bw$ are nonnegative on every time grid. If $\theta<\theta^*_w$, then for every $T$ there is a $\delta>0$, depending on $\theta$, $\gamma$, $G$, $\varphi$ and $T$, such that $\bw$ has a negative component on every time grid with $t_N=T$ and $t_N-t_{N-1}<\delta$.
\end{enumerate}
\end{theorem}

\begin{figure}[t]
\centering
\includegraphics[width=\textwidth]{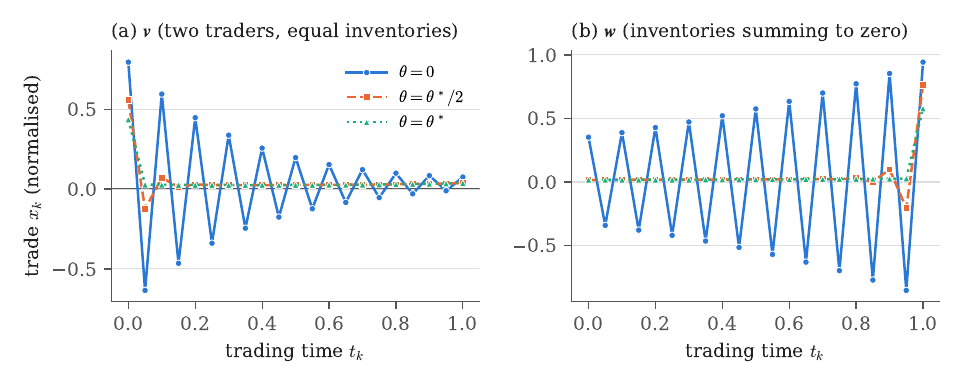}
\caption{The equilibrium vectors for $n=2$, $\gamma=0$ and $G(t)=1/(1+t)$, so that $\theta^*=1/4$, on the equidistant grid of $[0,1]$ with $20$ steps, at $\theta=0$, $\theta^*/2$ and $\theta^*$ (exact rational arithmetic). Without transaction costs both vectors alternate in sign. At $\theta^*/2$ the only negative components left are at the first steps for $\bv$ and at the last steps for $\bw$, as Theorem~\ref{thm:oscillation} predicts; at $\theta^*$ all components are positive.}
\label{fig:equilibrium}
\end{figure}

Theorem~\ref{thm:main} collects Theorems~\ref{thm:positive} and~\ref{thm:oscillation}. The two levels coincide for $n=2$ and differ for $n\ge3$. They are levels that work on every grid; the level needed on one particular grid is lower (Figure~\ref{fig:threshold}), and for $\bw$ we compute it exactly in Proposition~\ref{prop:exact}. The theorem is a statement about the two basis vectors of the equilibrium. It implies that no trader trades against the direction of liquidation when all inventories are equal, where each trader uses $X_1\bv$, and when the inventories sum to zero, where trader $i$ uses $X_i\bw$; these are the two cases singled out in \citet[Section 2.1]{LS}. For other inventories it does not: see Proposition~\ref{prop:inventory} and Example~\ref{ex:inventory}. Figure~\ref{fig:equilibrium} shows the two vectors below and at the critical level, and Table~\ref{tab:sharp} shows which hypotheses are needed.

\begin{table}[ht]
\centering
\begin{tabular}{lcc}
\toprule
Assumption on $G$ & $\bw$ at $\theta\ge G(0)/4$ & $\bv$ at $\theta\ge(n-1)G(0)/4$\\
\midrule
positive definite & fails (Prop.~\ref{prop:counter}(i)) & fails (Prop.~\ref{prop:counter}(ii))\\
nonincreasing & holds (Thm.~\ref{thm:monotone}) & fails (Prop.~\ref{prop:counter}(ii))\\
convex and nonincreasing & holds (Thm.~\ref{thm:positive}) & holds (Thm.~\ref{thm:positive})\\
\bottomrule
\end{tabular}
\caption{Whether all components are nonnegative on every grid at and above the conjectured critical level. ``Fails'' means that a counterexample is given; the counterexamples are for $n=2$ and $\gamma=0$. For $\bv$ with $\gamma>0$, the theorem also assumes that $\varphi$ is convex, and the example after Theorem~\ref{thm:positive} shows that monotonicity of $\varphi$ is not enough. The counterexamples show that the two broader classes of kernels are not sufficient; they do not show that convexity is necessary for an individual kernel.}
\label{tab:sharp}
\end{table}

\paragraph{Interpretation.} The kernel $G$ describes transient price impact: $G(0)$ is the immediate impact of a unit trade, which then decays. We follow Luo and Schied \citeyearpar[Section 2.1]{LS} in treating $\theta$ as an additional quadratic cost of trading, such as slippage or a transaction tax, that is separate from the transient impact described by $G$; Schied and Zhang \citeyearpar{SZ} also allow an interpretation of this cost as temporary price impact. The matrices and the results do not depend on the interpretation. Theorem~\ref{thm:main} concerns the two vectors that span the equilibrium. When all traders start with the same inventory, each of them trades a multiple of $\bv$, and the theorem says that on every time grid they trade only in the direction of their liquidation if and only if $\theta\ge(n-1)G(0)/4$. When the inventories sum to zero, each trader trades a multiple of $\bw$, and the level is $G(0)/4$. Below these levels, and on suitable grids, the equilibrium in these two cases contains trades against the direction of liquidation, purchases by a seller or sales by a buyer, which exist only because of the strategic interaction; by Theorem~\ref{thm:oscillation} they occur at the start of trading for $\bv$ and at the end for $\bw$. A negative component means that the sign of the trades changes at least once, not that it alternates throughout. For inventories that are neither equal nor balanced, nonnegativity of $\bv$ and $\bw$ is not enough: a trader whose inventory is below the average holds $\bw$ with a negative weight and can buy back at the critical level and above it; in Example~\ref{ex:inventory} this happens for all $\theta$ up to $3.5$ times the critical level. Proposition~\ref{prop:inventory} gives the exact condition on the inventories. The critical levels depend on the kernel only through $G(0)$, provided that the impact decays fast at first and slowly later, which is what convexity of $G$ means and what the exponential and power-law kernels used in the literature do. The counterexamples show that positive definiteness or monotonicity alone do not guarantee this. These are statements about a stylised model; we make no claim about the size of these effects in markets.

In detail, with the status of each result in brackets:
\begin{itemize}
\item Theorem~\ref{thm:positive}: nonnegativity of $\bv$ and $\bw$ at and above the critical levels, on every grid and for every $\gamma\ge0$, and strict positivity above them. [Nonnegativity: Lean, assuming the invertibility of $A_c$, which Lemmas~\ref{lem:pd} and~\ref{lem:welldef} prove by hand. Strict positivity: by hand.]
\item Theorem~\ref{thm:oscillation}: negative components below the critical levels. It does not use convexity. [Lean.]
\item Corollary~\ref{cor:SZ}: the conjecture of Schied and Zhang holds for convex kernels, on arbitrary grids. Corollary~\ref{cor:LS}: both conjectures of Luo and Schied hold, for every $\gamma$ separately and with explicit bounds on each grid. [Lean, in the form stated in Section~\ref{sec:code}; the halves for $\bv$ assume invertibility as above.]
\item Theorem~\ref{thm:monotone}: for $\bw$, monotonicity of $G$ is enough, the variance function need not be convex, and the condition involves only the single steps of the grid. The proof is a backward recursion and does not use the differenced matrix; it also computes $\bw$ in $O(N^2)$ arithmetic operations (Algorithm~1). [Lean, including invertibility.]
\item Proposition~\ref{prop:counter}: the conjecture of Schied and Zhang is false for general positive definite kernels. [Exact rational arithmetic and Lean for the numerical values; positive definiteness by hand.]
\item Proposition~\ref{prop:exact}: the exact critical level for $\bw$ on a grid whose last step is binding, with an example showing that on other grids the set of costs with a negative component need not be an interval. [The proposition: Lean. The example: exact rational arithmetic.]
\item Proposition~\ref{prop:inventory} and Example~\ref{ex:inventory}: which inventories give one-directional strategies, with an example in which a trader buys back for all $\theta<7/8=3.5\,\theta^*$. [Elementary; the equivalence and the example are in Lean, and the example is also checked in exact rational arithmetic.]
\end{itemize}
Remark~\ref{rem:smooth}, Table~\ref{tab:scan}, panel (a) of Figure~\ref{fig:threshold} and the numerical observations in Question~\ref{q:which} rest on double-precision computations and are used in no proof. The formal verification is described in Section~\ref{sec:code}.

\paragraph{Overview of the argument.} The vector $\bv$ is the normalised solution of $A_cx=\1$ for $c=n$, and $\bw$ for $c=0$; the matrix $A_c$ is defined in \eqref{eq:Ac} and is symmetric only for $c=1$. Let $T_\T$ be the second-difference operator of the grid, \eqref{eq:T}. Since $T_\T\1=0$, every solution of $A_cx=\lambda\1$ satisfies $Kx=0$ with $K=T_\T A_c$, and the columns of $K$ sum to zero because $\1^\top T_\T=0$. If the off-diagonal entries of $K$ are nonpositive, then $-K_{ij}\ge0$ can be read as the rate at which mass flows from grid point $j$ to grid point $i$, and the vanishing column sums say that the mass leaving a point equals the sum of these rates. A vector $x$ with $Kx=0$ is then a distribution of mass that the flows leave unchanged, that is, a stationary vector of a continuous-time Markov chain on the grid with generator $-K^\top$, and such a vector can be chosen nonnegative. Lemma~\ref{lem:Z} proves this directly, by elimination. No irreducibility or ergodicity of the chain is needed: that the null vector is unique up to a factor follows from the invertibility of $A_c$, and so $x$ is a multiple of the nonnegative one. Everything therefore comes down to the signs of the entries of $K$.

On three grid points $t_0<t_1<t_2$, with steps $h_0,h_1$, with $\gamma=0$ and with $D=D_c$, the off-diagonal entries of $K$ are
\begin{align*}
K_{01}&=-\frac{D-G(h_0)}{h_0}, & K_{02}&=-\frac{G(h_1)-G(h_0+h_1)}{h_0},\\
K_{10}&=\frac{cG(h_0)-D}{h_0}+\frac{c\big(G(h_0)-G(h_0+h_1)\big)}{h_1}, & K_{12}&=\frac{G(h_1)-G(h_0+h_1)}{h_0}-\frac{D-G(h_1)}{h_1},\\
K_{20}&=\frac{c\big(G(h_0+h_1)-G(h_0)\big)}{h_1}, & K_{21}&=\frac{cG(h_1)-D}{h_1},
\end{align*}
and $K_{00}=(D-cG(h_0))/h_0$. The corner entries $K_{02}$ and $K_{20}$ are nonpositive because $G$ is nonincreasing, and so are $K_{01}$ and $K_{21}$ once $D\ge G(0)$ and $D\ge cG(0)$. Convexity enters in the two interior entries next to the diagonal: comparing the slopes of $G$ over $[0,h]$ and $[h,h+h']$ gives
\[
K_{12}\le-\frac{D-G(0)}{h_1},\qquad K_{10}\le-\frac{D-cG(0)}{h_0}.
\]
With $D_c=\frac{c+1}{2}G(0)+2\theta$, the two conditions $D_c\ge G(0)$ and $D_c\ge cG(0)$ together read $\theta\ge|c-1|G(0)/4$: this is the critical level. On a fixed grid the two conditions are sufficient for these signs and not necessary; Theorem~\ref{thm:oscillation} shows that they cannot be weakened uniformly over all grids. For $c=1$ they hold for every $\theta\ge0$, and what remains is the convexity inequality that Alfonsi, Schied and Slynko used for a single trader (see below). Conversely, if $G$ is continuous at $0$ and $h_0\to0$, the sign of $K_{00}$ tends to that of $D-cG(0)$, which is negative below the level $(c-1)G(0)/4$; the first rows of $Kx=0$ then force a negative component of $x$ (Theorem~\ref{thm:oscillation}(a)). The last row plays the same role for $\bw$. On a general grid the same computation, row by row, is Lemma~\ref{lem:K}. Risk aversion adds only nonpositive off-diagonal entries to $K$ and does not change the first column, which is why the critical level for $\bv$ does not depend on $\gamma$.

For $\bw$ on equidistant grids, the system is triangular and its solution is a renewal sequence. In that form, positivity for monotone kernels is a known fact about discrete Volterra equations \citep{Vecchio,FSZ}; we became aware of it through a search for parallels outside finance. Log-convexity, which the argument of \citet{SZ} uses, gives the stronger property that the trades are monotone in time.

\paragraph{Related work.}\label{sec:intro-related} For a single trader, Alfonsi, Schied and Slynko \citeyearpar{ASS} showed that optimal strategies are buy-only or sell-only when $G$ is convex and nonincreasing, and that they oscillate for some kernels that are not convex; our Theorem~\ref{thm:positive} contains their nonnegativity statement as the case $n=1$, and the remarks after that theorem compare the two statements on strict positivity. Their proof \citep[Theorem 1 and Lemma 1]{ASS}, see also \citet[pp.~33--35]{Klock}, is an induction on the number of trading dates: it deletes grid points one at a time and rests on the convexity inequality $G(|t_k-t_l|)\le\lambda G(|t_{k-1}-t_l|)+(1-\lambda)G(|t_{k+1}-t_l|)$ for $t_k=\lambda t_{k-1}+(1-\lambda)t_{k+1}$ and $l\ne k$. This is the off-diagonal sign condition of Lemma~\ref{lem:K} away from the diagonal, so for $n=1$ our argument repackages theirs. Their argument uses the symmetry of the matrix, through a duality lemma for invertible symmetric matrices that they adapt from the literature on positively weighted portfolios, and does not apply directly for $c\ne1$, where $A_c$ is not symmetric; there the entries next to the diagonal, which produce the critical level, are the new ingredient. The kernel $1/(1+t^2)$ of Proposition~\ref{prop:counter}(ii) is their Example 4, and their Proposition 3 shows, for a single trader without transaction costs, that a failure of convexity near the origin produces a change of sign already on a grid of three dates. Schied, Strehle and Zhang \citeyearpar{SSZ} studied the high-frequency limit for exponential kernels; as summarised in \citet[Section 2.4]{SZ}, a continuous-time equilibrium with nonzero inventories exists there only for $\theta=\theta^*$. Schied and Zhang already multiplied by a tridiagonal matrix to obtain an $M$-matrix for $\bv$ in the exponential case \citep[Lemmas 3.11 and 3.12]{SZ}, with a multiplier that depends on the kernel; here the multiplier is the same for every kernel. For the linear kernel $G(t)=a-t$, the product of $T_\T$ with $\Gamma$ is, up to sign, the product of the Laplacian and the distance matrix of a weighted path, which Bapat, Kirkland and Neumann computed for all weighted trees \citeyearpar[Lemma 4.1]{BKN}; Lemma~\ref{lem:K} can be read as a one-sided extension of that identity from linear to convex kernels. Strehle \citeyearpar{Strehle} treated several traders and Cordoni and Lillo \citeyearpar{CL} several assets; Nutz and Prosperi \citeyearpar{NP} give closed-form discrete equilibria for the exponential kernel and study their high-frequency limit. Closest to our results, Campbell and Nutz \citeyearpar{CN} show for the continuous-time game with an Obizhaeva--Wang kernel that an equilibrium exists if and only if block trades at the initial and at the terminal time carry specific costs, and they note that these two values coincide with the levels conjectured by Luo and Schied. This matches the mechanism found here, where the first step of the grid decides the sign pattern of $\bv$ and the last step that of $\bw$. To our knowledge none of these works proves or disproves the discrete-time conjectures addressed here; we searched the papers citing \citet{SZ}, \citet{LS} or \citet{SSZ} that are indexed by OpenAlex and Semantic Scholar in November 2026.

Two limitations of this paper should be stated plainly. First, the search for earlier proofs was a search of indexed citing works and of the literature on Volterra equations, renewal sequences and $M$-matrices; it cannot exclude that the differencing argument appears elsewhere. We read \citet{ASS} in the preprint version of 22 August 2011 (SSRN 1498514), not in the journal version; Theorem 1, Corollary 1 and Proposition 2 carry there the numbers under which \citet{SZ} and \citet{LS} cite the journal version, while the numbers of the other items that we cite (Lemma 1, Proposition 3, Examples 4 and 5, Figure 9) are those of the preprint and have not been compared with the journal version. No proof in this paper depends on \citet{ASS}: the positive definiteness of convex kernels, which \citet{SZ} and \citet{LS} take from the literature, is proved in Appendix~\ref{sec:pd}. Second, the statements about \citet{SZ} and \citet{LS}, including the conjectures quoted above, refer to the last versions that the authors posted on arXiv (version 7 of 8 May 2017 and version 2 of 17 June 2019), which are cited in the references; we did not have access to the typeset journal versions and have not compared the two.

\section{Setting and results}\label{sec:results}

\subsection{The game and the equilibrium vectors}

We use the model of Luo and Schied \citeyearpar{LS}, which contains that of Schied and Zhang \citeyearpar{SZ} as the case $n=2$, $\gamma=0$. Fix a time grid $\T=\{t_0,\dots,t_N\}$ with $0\le t_0<t_1<\dots<t_N$ and $N\ge1$, so that there are $N$ steps and $N+1$ trading dates, and write $h_i=t_{i+1}-t_i$. The unaffected price $S^0$ is a square-integrable, right-continuous martingale, and $\varphi(t)=\operatorname{Var}(S^0_t)$, so that $\varphi$ is nonnegative and nondecreasing; in the Bachelier model $S^0_t=S_0+\sigma B_t$ and $\varphi(t)=\sigma^2t$. There are $n$ traders. Trader $i$ holds $X_i\in\R$ shares before $t_0$ and must hold none after $t_N$. A strategy of trader $i$ is a vector $\boldsymbol\xi_i=(\xi_{i,0},\dots,\xi_{i,N})$ with $\sum_k\xi_{i,k}=X_i$, where $\xi_{i,k}>0$ is a sale at time $t_k$ and $\xi_{i,k}<0$ a purchase. When all traders follow their strategies, the price is
\[
S_t=S^0_t-\sum_{t_k<t}G(t-t_k)\sum_{i=1}^n\xi_{i,k},
\]
where $G:[0,\infty)\to[0,\infty)$ is the decay kernel. An order moves the price linearly and is executed at the average of the prices before and after it, and orders placed at the same date are equally likely to be executed in either order. This gives trader $i$ the execution costs \citep[Definition 2.1]{LS}
\[
C_\T(\boldsymbol\xi_i\mid\boldsymbol\xi_{-i})=\sum_{k=0}^N\Big[\frac{G(0)}{2}\xi_{i,k}^2-S_{t_k}\xi_{i,k}+\frac{G(0)}{2}\sum_{j\ne i}\xi_{i,k}\xi_{j,k}+\theta\,\xi_{i,k}^2\Big],
\]
where $\theta\ge0$ is the level of quadratic transaction costs. All traders know each other's strategies and have the same risk aversion $\gamma\ge0$. A \emph{Nash equilibrium for mean-variance optimisation} is a collection of \emph{deterministic} strategies $(\boldsymbol\xi_1^*,\dots,\boldsymbol\xi_n^*)$ such that each $\boldsymbol\xi_i^*$ minimises $\mathbb E[C_\T(\boldsymbol\xi\mid\boldsymbol\xi^*_{-i})]+\frac\gamma2\operatorname{Var}[C_\T(\boldsymbol\xi\mid\boldsymbol\xi^*_{-i})]$ over the deterministic strategies $\boldsymbol\xi$ with $\sum_k\xi_k=X_i$ \citep[Definition 2.2(a)]{LS}.

For $\theta,\gamma\ge0$ define the $(N+1)\times(N+1)$ matrices, with indices $i,j=0,\dots,N$,
\[
\Gamma_{ij}=G(|t_i-t_j|),\qquad \Phi_{ij}=\varphi(t_i\wedge t_j),\qquad
\Gamma^{\gamma,\theta}=\Gamma+\gamma\Phi+2\theta\,\Id,
\]
and the lower triangular matrix $\wt\Gamma$ with $\wt\Gamma_{ij}=\Gamma_{ij}$ for $i>j$, $\wt\Gamma_{ii}=G(0)/2$ and $\wt\Gamma_{ij}=0$ for $i<j$. The matrix $\Phi$ is the covariance matrix of $(S^0_{t_0},\dots,S^0_{t_N})$. For $n\ge1$ traders set
\begin{equation}\label{eq:vw}
\bv=\frac{\big[\Gamma^{\gamma,\theta}+(n-1)\wt\Gamma\big]^{-1}\1}{\1^\top\big[\Gamma^{\gamma,\theta}+(n-1)\wt\Gamma\big]^{-1}\1},
\qquad
\bw=\frac{\big[\Gamma^{\gamma,\theta}-\wt\Gamma\big]^{-1}\1}{\1^\top\big[\Gamma^{\gamma,\theta}-\wt\Gamma\big]^{-1}\1}.
\end{equation}
If $t\mapsto G(|t|)$ is strictly positive definite, then these vectors are well defined and, for all inventories $X_1,\dots,X_n$ with average $\bar X$, the strategies
\begin{equation}\label{eq:equilibrium}
\boldsymbol\xi_i^*=\bar X\bv+(X_i-\bar X)\bw,\qquad i=1,\dots,n,
\end{equation}
form the unique Nash equilibrium for mean-variance optimisation \citep[Theorem 2.4]{LS}. For $n=2$ and $\gamma=0$ this is \citet[Theorem 2.5]{SZ}, where the equilibrium is moreover shown to be the unique one among adapted strategies. For $\gamma>0$ the equilibrium is one over deterministic strategies; in the Bachelier model the strategies \eqref{eq:equilibrium} also form a Nash equilibrium for the maximisation of expected exponential utility over adapted strategies, for which uniqueness is not known \citep[Theorem 2.4 and Remark 2.5]{LS}. We do not extend these existence results. All results below are statements about the vectors $\bv$ and $\bw$, that is, about the matrices in \eqref{eq:vw}; their interpretation as statements about the equilibrium of the game requires strict positive definiteness, which holds for convex, nonincreasing, nonconstant kernels (Lemma~\ref{lem:pd}).

The vector $\bv$ is the common strategy, per unit of inventory, when all inventories are equal, and $\bw$ describes the strategies when the inventories sum to zero. For a trader with a positive inventory in one of these two cases, a negative component is a trade against the direction of liquidation. Individual strategies for other inventories are treated in Section~\ref{sec:inventory}.

It is convenient to treat both vectors at once. For a real parameter $c\ge0$, which need not be an integer (the extension to real $c$ is a statement about matrices, not about a game with a fractional number of traders), put
\begin{equation}\label{eq:Ac}
A_c=\Gamma^{\gamma,\theta}+(c-1)\wt\Gamma,\qquad D_c=\frac{c+1}{2}\,G(0)+2\theta .
\end{equation}
Thus $A_c$ has the entries $G(t_j-t_i)+\gamma\varphi(t_i)$ above the diagonal, $cG(t_i-t_j)+\gamma\varphi(t_j)$ below it, and $D_c+\gamma\varphi(t_i)$ on it. The vector $\bv$ is the normalised solution of $A_n x=\1$, where $c=n$ is the number of traders, the vector $\bw$ is that of $A_0x=\1$, and $c=1$ gives the single-trader problem.

\subsection{Positivity at and above the critical level}

\begin{theorem}\label{thm:positive}
Let $G:[0,\infty)\to[0,\infty)$ be convex, nonincreasing and nonconstant, let $\varphi$ be nonnegative, nondecreasing and convex on $[t_0,t_N]$, and let $\gamma\ge0$ and $c\ge0$. If
\[
\theta\ \ge\ \frac{|c-1|}{4}\,G(0),
\]
then all components of $A_c^{-1}\1$ are nonnegative, for every time grid $\T$; if the inequality is strict, they are strictly positive. In particular:
\begin{enumerate}
\item[\rm(a)] if $\theta\ge(n-1)G(0)/4$, all components of $\bv$ are nonnegative;
\item[\rm(b)] if $\theta\ge G(0)/4$, all components of $\bw$ are nonnegative.
\end{enumerate}
\end{theorem}

The hypothesis on $\varphi$ holds in the Bachelier model, where $\varphi(t)=\sigma^2t$, and trivially when $\gamma=0$. For part (a) with $\gamma>0$ it cannot be dropped: for $G(t)=1/(1+t)$, $\varphi(t)=\min(t,1)$, $n=2$, $\gamma=10$, $\theta=1/4$ and the grid $\{0,1,2\}$ one finds $A_2^{-1}\1=\big(\frac{329}{666},-\frac{34}{999},\frac{29}{333}\big)$. So for $\bv$ and $\gamma>0$, monotonicity of $\varphi$ is not sufficient. For a single trader this was observed by \citet[Figure 9]{ASS}, who display a mean-variance optimal strategy with trades of both signs for the convex kernel $(1+t)^{-0.4}$ and the concave function $\varphi(t)=\sigma^2t^{1/5}$. Convexity of $\varphi$ enters the proof in one place: it makes the contribution of $\gamma\Phi$ to the off-diagonal entries of the differenced matrix $K=T_\T A_c$ nonpositive (Lemma~\ref{lem:K}). Without convexity this contribution can be positive, for $c=0$ as well as for $c=n$: for the dates $0,1,2$ and $\varphi(t)=\min(t,1)$, the entry $(1,2)$ of $T_\T\Phi$ equals $1$. So the proof of Theorem~\ref{thm:positive} needs the assumption for both vectors. For $\bw$ the assumption can nevertheless be dropped, because Theorem~\ref{thm:monotone} is proved by a different argument that does not use $K$: for $c=0$ the matrix $A_0$ is upper triangular up to the terms $\gamma\varphi(t_j)$ below the diagonal, and subtracting consecutive rows gives the backward recursion \eqref{eq:wrec}, in which $\varphi$ enters only through its increments $\varphi(t_{i+1})-\varphi(t_i)\ge0$. Monotonicity of $\varphi$ is all that this uses.

The theorem uses the invertibility of $A_c$, which follows from the strict positive definiteness of the kernel (Lemma~\ref{lem:welldef}). That a convex, nonincreasing kernel is positive definite is classical \citep{Polya}, and the strict statement for nonconstant kernels is \citet[Proposition 2]{ASS}, proved there by Fourier analysis. Lemma~\ref{lem:pd} in Appendix~\ref{sec:pd} gives an elementary, self-contained proof. Like their statement, it covers a positive limit of $G$ at infinity and a downward jump of $G$ at $0$, the only discontinuity that a convex function on $[0,\infty)$ can have. The examples used in \citet{SZ} and \citet{LS}, namely $\lambda e^{-\rho t}+\gamma_0$ and $(1+t)^{-p}$, are convex, nonincreasing and nonconstant, as is the capped linear kernel $(1-t)^+$, which is not log-convex.

For $c=1$ the condition is void, and the theorem states that single-trader strategies never change sign when $G$ is convex. This is \citet[Theorem 1]{ASS} and, with risk aversion and convex $\varphi$, their Corollary 1; see also \citet[Remark 2.11]{SZ} and \citet[Section 2.1]{LS}. Indeed $A_1$ is symmetric, and it is the matrix of their single-trader problem for the kernel that equals $G$ on $(0,\infty)$ and takes the value $G(0)+2\theta$ at $0$, which is again convex: for a single trader the cost $\theta$ is what they call instantaneous impact. The two statements on strict positivity differ. Theirs requires $G$ to be strictly convex and then holds also for $\theta=0$; ours requires $\theta>0$ when $c=1$ and holds for every convex kernel. Neither contains the other.

\subsection{Oscillations below the critical level}

\begin{theorem}\label{thm:oscillation}
Let $G:[0,\infty)\to[0,\infty)$ be such that $t\mapsto G(|t|)$ is strictly positive definite, let $\varphi$ be nonnegative and nondecreasing, and let $\gamma\ge0$.
\begin{enumerate}
\item[\rm(a)] Let $n\ge2$ and let $G$ be nonincreasing. If
\[
\frac{n+1}{2}\,G(0)+2\theta\ <\ n\,G(t_1-t_0),
\]
then $\bv$ has a strictly negative component.
\item[\rm(b)] If
\[
\frac12\,G(0)+2\theta+\gamma\big(\varphi(t_N)-\varphi(t_{N-1})\big)\ <\ G(t_N-t_{N-1}),
\]
then $\bw$ has a strictly negative component. More precisely, $w_N$ and $w_{N-1}$ are nonzero and have opposite signs.
\end{enumerate}
\end{theorem}

The theorem gives at least one negative component and, since the components sum to one, at least one positive component; it does not assert that the signs alternate throughout. Its conditions concern the first or the last step of the given grid. They do not say that every fixed grid produces a negative component as soon as $\theta$ is below the critical level, and in general this is false (Proposition~\ref{prop:exact}).

If $G$ is continuous at $0$, the right-hand side in (a) tends to $nG(0)$ as the first step $t_1-t_0$ shrinks, so the condition becomes $\theta<(n-1)G(0)/4$. If in addition $\varphi$ is continuous, the condition in (b) becomes $\theta<G(0)/4$ as the last step shrinks, for each fixed $\gamma$; how short the last step has to be depends on $\gamma$ and on the increment of $\varphi$ over it, and we claim no bound that is uniform in $\gamma$. For kernels that are continuous at $0$, Theorems~\ref{thm:positive} and~\ref{thm:oscillation} therefore identify exactly the universal critical levels, that is, the smallest levels that work on every grid; the level of a single grid, and the level for individual strategies with given inventories, are different quantities (Sections~\ref{sec:exact} and~\ref{sec:inventory}). Continuity matters, because a drop of $G$ from its value $G(0)$ to its right-hand limit $G(0+)$, of size $J=G(0)-G(0+)$, acts like additional transaction costs: by \eqref{eq:Ac}, the matrix $A_c$ of $G$ at level $\theta$ is the matrix $A_c$ of the continuous kernel $G_{\mathrm c}$ that equals $G$ on $(0,\infty)$, at level $\theta+(c+1)J/4$. For example, if $G(0)=2$ and $G(t)=1/(1+t)$ for $t>0$, then Theorem~\ref{thm:positive} applied to $G_{\mathrm c}$ shows that $\bv$ and $\bw$ are nonnegative for every $\theta\ge0$ and every $n$, although $G(0)/4>0$. In general, if $G_{\mathrm c}$ is nonconstant, the levels that work on every grid and are sharp in the sense of Theorem~\ref{thm:main} are $\max\{0,[(n-1)G(0+)-(n+1)J]/4\}$ for $\bv$ and $\max\{0,[G(0+)-J]/4\}$ for $\bw$. For $\gamma=0$, compare \citet[Proposition 2.8]{SZ}, which shows that the last three components of $\bw$ alternate in sign on grids whose last two steps are small.

\begin{corollary}[The conjecture of Schied and Zhang for convex kernels]\label{cor:SZ}
Let $n=2$ and $\gamma=0$, and let $G$ be convex, nonincreasing, nonconstant and continuous at $0$. The following are equivalent.
\begin{enumerate}
\item[\rm(a)] For every time grid, all components of $\bw$ are nonnegative.
\item[\rm(b)] $\theta\ge\theta^*=G(0)/4$.
\item[\rm(c)] For every time grid, all components of $\bv$ are nonnegative.
\end{enumerate}
The equivalence remains true if ``every time grid'' is replaced by ``every equidistant time grid $\{kT/N: k=0,\dots,N\}$ with $N\ge1$ and $T>0$'', which is the formulation of\/ \citet[Theorem 2.7]{SZ}.
\end{corollary}

\begin{corollary}[The conjectures of Luo and Schied]\label{cor:LS}
Let $G$ be convex, nonincreasing and nonconstant with $G$ continuous at $0$, let $\varphi$ be nonnegative, nondecreasing, convex and continuous, and consider the equidistant grids $\T_N=\{kT/N:k=0,\dots,N\}$ for a fixed $T>0$. For $n\ge2$ and $\gamma\ge0$ let
\[
\theta_v(n,N,\gamma)=\sup\{\theta\ge0:\ \bv \text{ has a negative component on } \T_N\},
\]
and define $\theta_w(N,\gamma)$ in the same way for $\bw$, with $\sup\emptyset=0$. Put $\theta^*_v=(n-1)G(0)/4$ and $\theta^*_w=G(0)/4$. Then, for all $N\ge1$ and $\gamma\ge0$,
\begin{align*}
\max\Big\{0,\ \theta^*_v-\frac n2\big(G(0)-G(T/N)\big)\Big\}&\le\theta_v(n,N,\gamma)\le\theta^*_v,\\
\max\Big\{0,\ \theta^*_w-\frac12\big(G(0)-G(T/N)\big)-\frac\gamma2\big(\varphi(T)-\varphi(T-T/N)\big)\Big\}&\le\theta_w(N,\gamma)\le\theta^*_w .
\end{align*}
Consequently, for every $\gamma\ge0$,
\[
\lim_{N\to\infty}\theta_v(n,N,\gamma)=\frac{n-1}{4}\,G(0)\qquad\text{and}\qquad \lim_{N\to\infty}\theta_w(N,\gamma)=\frac14\,G(0).
\]
In particular $\sup_{N,\gamma}\theta_v(n,N,\gamma)=(n-1)G(0)/4$ and $\sup_{N,\gamma}\theta_w(N,\gamma)=G(0)/4$, which for $G(t)=e^{-t}$, $T=1$ and $\varphi(t)=t$ are conjectures \textup{(11)} and \textup{(12)} of\/ \citet{LS}.
\end{corollary}

\begin{figure}[t]
\centering
\includegraphics[width=\textwidth]{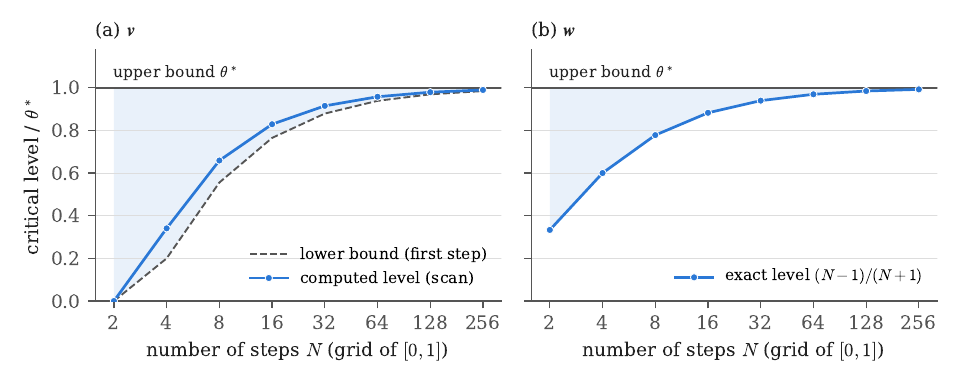}
\caption{The critical level of the equidistant grid of $[0,1]$ with $N$ steps, divided by $\theta^*=G(0)/4$, for $n=2$, $\gamma=0$ and $G(t)=1/(1+t)$. (a) For $\bv$: the largest $\theta$ at which $\bv$ has a component below $-10^{-12}$, found in double precision by scanning $\theta/\theta^*$ over $[0,1.02]$ in steps of $5\cdot10^{-4}$ and then bisecting in the last bracket. On the scanned values, the set of $\theta$ at which a negative component occurs was an initial interval of $[0,1.02]\,\theta^*$ for every $N$: for $N=2$ it was empty, so that the level is $0$ (for $N=2$ the components of $\bv$ are quotients of polynomials in $\theta$ with positive coefficients, so $\bv$ is positive for every $\theta\ge0$), and for $N\ge4$ the indicator of a negative component changed exactly once. This is an observation on the scan grid, not a proof that the sign changes only once. The computed level is therefore an approximation: a negative component at a value of $\theta$ between two scan points is not excluded. The level lies between the lower bound $4G(1/N)-3$ of Corollary~\ref{cor:LS} and the upper bound $1$. (b) For $\bw$: the exact level $(N-1)/(N+1)$ of Proposition~\ref{prop:exact}, which coincides with the lower bound of Corollary~\ref{cor:LS}.}
\label{fig:threshold}
\end{figure}

Here we read the level ``at which $\min_iv_i$ becomes nonnegative'' of \citet{LS} as the supremum of the levels at which $\bv$ has a negative component. This definition does not assume that the set of such levels is an interval, and in general it is not (Section~\ref{sec:exact}). The bounds also show how fine a grid must be before a negative component can be detected near the critical level. If $G(0)-G(h)\le L_Gh^{\alpha}$ and $\varphi(T)-\varphi(T-h)\le L_\varphi h^{\beta}$ for small $h$, then
\[
0\le\theta^*_v-\theta_v(n,N,\gamma)\le\frac n2L_G\Big(\frac TN\Big)^{\alpha},\qquad
0\le\theta^*_w-\theta_w(N,\gamma)\le\frac12L_G\Big(\frac TN\Big)^{\alpha}+\frac\gamma2L_\varphi\Big(\frac TN\Big)^{\beta}.
\]
For a kernel with a finite right derivative at $0$ and a Lipschitz continuous variance function both gaps are $O(1/N)$; the constant for $\bw$ depends on $\gamma$. These are upper bounds for the gaps, not asymptotic equivalents. Figure~\ref{fig:threshold} illustrates the corollary for $\gamma=0$.

Luo and Schied observe that risk aversion damps the oscillations of $\bw$ on a given grid. The corollary shows that it does not lower the critical level: the limit over $N$ equals $G(0)/4$ for each $\gamma$ separately. For equidistant grids with step $h$ and an affine variance function $\varphi(t)=a+bt$, Proposition~\ref{prop:exact} shows that risk aversion lowers the level of the grid for $\bw$ by $\gamma bh/2$, until that level reaches zero. More generally, the formula of Proposition~\ref{prop:exact} applies under the condition stated there, that the last step of the grid is the binding one; we do not assert it for arbitrary irregular grids, and Section~\ref{sec:exact} gives an example in which it fails.

\subsection{Monotone kernels}

For $\bw$, convexity can be dropped, both for $G$ and for $\varphi$, and positive definiteness is not needed either.

\begin{theorem}\label{thm:monotone}
Let $G:[0,\infty)\to[0,\infty)$ be nonincreasing with $G(0)>0$, let $\varphi$ be nonnegative and nondecreasing, and let $\gamma,\theta\ge0$. Put $d=G(0)/2+2\theta$ and $\Delta_i=\varphi(t_{i+1})-\varphi(t_i)$. If
\begin{equation}\label{eq:step}
G(h_i)\le d+\gamma\Delta_i\qquad\text{for } i=0,\dots,N-1,
\end{equation}
then $\Gamma^{\gamma,\theta}-\wt\Gamma$ is invertible and all components of $(\Gamma^{\gamma,\theta}-\wt\Gamma)^{-1}\1$ are nonnegative; if all inequalities in \eqref{eq:step} are strict, they are strictly positive. In particular, if $\theta\ge G(0)/4$, the conclusion holds on every time grid.
\end{theorem}

Condition \eqref{eq:step} involves only the single steps of the grid, and $\theta\ge G(0)/4$ implies it because then $d\ge G(0)\ge G(h_i)$. The theorem is a statement about the matrix $\Gamma^{\gamma,\theta}-\wt\Gamma$. It shows that $\bw$ is well defined and nonnegative; it does not by itself give the existence or uniqueness of an equilibrium of the game, which in \citet{LS} rests on strict positive definiteness and also involves the matrix that defines $\bv$.

The proof is constructive, and it gives a simple way to compute $\bw$ without forming or factorising a matrix.

\begin{quote}
\textbf{Algorithm 1} (backward recursion for $\bw$). Input: the grid, $G$, $\varphi$, $\gamma$ and $d=G(0)/2+2\theta$.
\begin{enumerate}
\item Set $\alpha_N=1$.
\item For $i=N-1,N-2,\dots,0$, with $\Delta_i=\varphi(t_{i+1})-\varphi(t_i)$, set
\[
\alpha_i=\frac1d\Big[\big(d-G(h_i)+\gamma\Delta_i\big)\alpha_{i+1}+\sum_{j=i+2}^{N}\big(G(t_j-t_{i+1})-G(t_j-t_i)+\gamma\Delta_i\big)\alpha_j\Big].
\]
\item Set $B=d+\gamma\varphi(t_N)+\gamma\sum_{j<N}\varphi(t_j)\alpha_j$, $x_N=1/B$ and $x_i=\alpha_ix_N$.
\item Set $Z=\sum_ix_i$ and return $\bw=x/Z$.
\end{enumerate}
\end{quote}

The recursion is \eqref{eq:wrec}, and $d>0$ because $G(0)>0$. The algorithm has two divisions beyond those by $d$, and they need different conditions. Steps 1 to 3 solve the unnormalised system $(\Gamma^{\gamma,\theta}-\wt\Gamma)x=\1$ whenever the scalar divisor $B$ of step 3 is not zero, whether or not \eqref{eq:step} holds. Step 4 requires in addition that the normalising sum $Z$ is not zero. Condition \eqref{eq:step} guarantees both: then all $\alpha_i$ are nonnegative and $\alpha_N=1$, so that $B\ge d>0$ and $Z=x_N\sum_i\alpha_i>0$. Without \eqref{eq:step} the normalising sum can vanish although $B\ne0$. For two trading dates, $G\equiv1$ and $\gamma=\theta=0$ one has $d=B=\frac12$, $\alpha=(-1,1)$ and $x=(-2,2)$; then $Z=0$, and $\bw$ is not defined. The algorithm uses $O(N^2)$ arithmetic operations, at most $N^2$ evaluations of $G$, and storage for the $N+1$ numbers $\alpha_i$ besides its input, compared with $O(N^3)$ arithmetic operations for the elimination of a general dense system. This is a count of operations and not a measured running time, and in exact rational arithmetic the cost of each operation grows with the size of the numbers. On equidistant grids with $\gamma=0$ the recursion is the classical one for renewal sequences mentioned below, and we do not claim that it is a new algorithm. The accompanying code checks that it agrees exactly with Gaussian elimination.

On an equidistant grid with step $h$ and for $\gamma=0$, the matrix $\Gamma^{0,\theta}-\wt\Gamma$ is an upper triangular Toeplitz matrix with first row $(d,a_1,a_2,\dots)$, where $d=G(0)/2+2\theta$ and $a_k=G(kh)$. Writing $u_j$ for the $(N-j)$th component of the solution, one has $d\,u_j+\sum_{k=1}^{j}a_ku_{j-k}=1$, so that $d\,u_j$ is the renewal sequence of the (possibly defective) probability distribution $f_1=(d-a_1)/d$, $f_k=(a_{k-1}-a_k)/d$ for $k\ge2$. This distribution is well defined exactly when $d\ge a_1\ge a_2\ge\cdots$, and then $0\le d\,u_j\le1$. In the language of discrete Volterra equations this is due to Vecchio \citeyearpar{Vecchio}; see \citet[Statement 2]{FSZ}. The Kaluza sign criterion \citep{Kaluza} used in \citet{SZ} yields the stronger statement that $u_j$ is nonincreasing in $j$, under the stronger hypothesis that the sequence is log-convex. In this setting \eqref{eq:step} is the condition $d\ge a_1$. Theorem~\ref{thm:monotone} extends the positivity statement to arbitrary grids and to $\gamma>0$.

\subsection{Counterexamples}

\begin{proposition}\label{prop:counter}
Let $n=2$ and $\gamma=0$.
\begin{enumerate}
\item[\rm(i)] The kernel $G_1(t)=(9/10)^{t}\,\big(1+\cos(2\pi t/3)\big)$ is continuous, nonnegative and strictly positive definite. On the grid $\{0,1,2,3\}$ and for $\theta=G_1(0)/4=1/2$,
\[
\bw=\frac{1}{151807}\,\big(-1673,\ 39880,\ 49600,\ 64000\big).
\]
\item[\rm(ii)] The kernel $G_2(t)=1/(1+t^2)$ is continuous, strictly positive, strictly decreasing and strictly positive definite, but not convex. On the equidistant grid with $N=4$ and $T=4/5$ and for $\theta=G_2(0)/4=1/4$, the second component of $\bv$ equals
\[
v_1=-\frac{52421434170942304}{94908984524711400105}\approx-5.5\cdot10^{-4},
\]
and on the equidistant grid with $N=8$ and $T=1$ one has $v_1\approx-0.0173$.
\end{enumerate}
Consequently, neither the implication {\rm(b)}$\Rightarrow${\rm(a)} nor the implication {\rm(b)}$\Rightarrow${\rm(c)} of\/ \citet[Theorem 2.7]{SZ} extends to all positive definite decay kernels.
\end{proposition}

Both kernels satisfy the standing assumptions of \citet{SZ}, where $G$ is required to be nonnegative with $G(|\cdot|)$ strictly positive definite, and where monotonicity is described as economically reasonable but ``not essential''. By Theorem~\ref{thm:monotone}, a counterexample for $\bw$ cannot be nonincreasing; in $G_1$ the impact of a trade is larger after three time units than after one, $G_1(3)=\frac{729}{500}>G_1(1)=\frac{9}{20}$. The second example is the more relevant one for applications, since $G_2$ is a decreasing kernel. It is Example 4 of \citet{ASS}, who display, for a single trader without transaction costs, optimal strategies for $G_2$ that oscillate more and more strongly as the grid is refined. Example (ii) shows that in the game the cost $\theta^*$ does not remove such sign changes from $\bv$. The two examples establish different things. Example (i) shows that strict positive definiteness alone does not give nonnegativity of $\bw$ at $\theta=G(0)/4$. Example (ii) shows that monotonicity, even together with strict positive definiteness, does not give nonnegativity of $\bv$. Neither shows that convexity is necessary for an individual kernel: convexity is a sufficient condition, and Question~\ref{q:which} asks what lies in between. In both examples the matrices are those of \eqref{eq:Ac} with $c=0$ and $c=2$, and the vectors are normalised as in \eqref{eq:vw}.

\subsection{The critical level of a fixed grid}\label{sec:exact}

The levels $\theta^*_v$ and $\theta^*_w$ are the smallest ones that work on every grid. On a given grid a smaller transaction cost can suffice, and for $\bw$ the level of the grid can be computed when its last step is the binding one in \eqref{eq:step}.

\begin{proposition}\label{prop:exact}
Let $G$, $\varphi$, $\gamma$, $\theta$, $d$ and $\Delta_i$ be as in Theorem~\ref{thm:monotone}, without assuming condition \eqref{eq:step}, and suppose that
\[
G(h_i)-\gamma\Delta_i\le G(h_{N-1})-\gamma\Delta_{N-1}\qquad\text{for } i=0,\dots,N-1 .
\]
\begin{enumerate}
\item[\rm(a)] If $d+\gamma\Delta_{N-1}\ge G(h_{N-1})$, then $\Gamma^{\gamma,\theta}-\wt\Gamma$ is invertible and all components of $(\Gamma^{\gamma,\theta}-\wt\Gamma)^{-1}\1$ are nonnegative.
\item[\rm(b)] If $d+\gamma\Delta_{N-1}<G(h_{N-1})$, then every solution $x$ of $(\Gamma^{\gamma,\theta}-\wt\Gamma)x=\1$ satisfies $x_{N-1}x_N<0$.
\end{enumerate}
Hence, whenever $\bw$ is defined, it is nonnegative if and only if
\[
\theta\ \ge\ \max\Big\{0,\ \frac{G(h_{N-1})}{2}-\frac{G(0)}{4}-\frac{\gamma\Delta_{N-1}}{2}\Big\}.
\]
The assumption holds on every grid whose last step is its shortest when $\gamma=0$, and on every equidistant grid when $\varphi$ is affine. In particular, on the equidistant grid with step $h=T/N$ and for $\varphi(t)=a+bt$ with $a,b\ge0$, the level of Corollary~\ref{cor:LS} is
\[
\theta_w(N,\gamma)=\max\Big\{0,\ \frac{G(h)}{2}-\frac{G(0)}{4}-\frac{\gamma bh}{2}\Big\}.
\]
\end{proposition}

For $G(t)=1/(1+t)$, $\gamma=0$ and $T=1$ this gives $\theta_w(N,0)/\theta^*=2G(1/N)-1=(N-1)/(N+1)$, the values in panel (b) of Figure~\ref{fig:threshold}. At a positive level $\theta=\theta_w(N,\gamma)$ one has $w_{N-1}=0<w_N$, so that ``nonnegative'' cannot be replaced by ``positive'' at the critical level of a fixed grid. The formula shows that on a fixed grid risk aversion lowers the level needed for $\bw$, by $\gamma bh/2$ until the level reaches zero, while the limit as $h\to0$ does not depend on $\gamma$. For $G(t)=1/(1+t)$ and $\varphi(t)=t$ on $[0,1]$ the level is $\theta_w(N,\gamma)=\max\{0,\frac{N-1}{4(N+1)}-\frac{\gamma}{2N}\}$:
\[
\begin{array}{r|cccc}
N & 2 & 4 & 10 & 20\\ \hline
\theta_w(N,0) & 1/12 & 3/20 & 9/44 & 19/84\\
\theta_w(N,1) & 0 & 1/40 & 17/110 & 169/840
\end{array}
\]
Both rows tend to $\theta^*_w=1/4$. This is a model illustration, not a calibrated estimate. For $\gamma=0$ and equidistant grids, part (a) is the classical condition $d\ge a_1$ of the renewal argument above, and we do not claim that the proposition is new in that case.

\paragraph{The assumption on the last step cannot be dropped.} Let $\gamma=0$, $G(t)=1/(1+t)$ and $\T=\{0,\frac1{10},1\}$, so that the first step is the short one and the last step is not binding. With $d=\frac12+2\theta$, the solution of $(\Gamma^{0,\theta}-\wt\Gamma)x=\1$ is
\[
x=\Big(\frac{8\,(836\,\theta^2-171\,\theta+5)}{209\,(4\theta+1)^3},\ \frac{2\,(76\,\theta-1)}{19\,(4\theta+1)^2},\ \frac{2}{4\theta+1}\Big).
\]
The sum of its components is $4\,(5016\,\theta^2+890\,\theta+109)/\big(209\,(4\theta+1)^3\big)$, which is positive for every $\theta\ge0$; so $\bw=x/\sum_ix_i$ is defined and its components have the signs of those of $x$. Hence $\bw$ has a negative component exactly for $\theta<\frac1{76}$, where $w_1<0$, and for $\theta_-<\theta<\theta_+$, where $w_0<0$; here $\theta_\pm=\frac{9}{88}\pm\frac{\sqrt{12521}}{1672}$, about $0.0353$ and $0.1692$. So the last-step formula, which would give the level $\frac1{76}$, is wrong on this grid, and the true level in the sense of Corollary~\ref{cor:LS} is $\theta_+$, below the value $\frac9{44}$ at which \eqref{eq:step} begins to hold. Moreover $\bw$ is nonnegative for $\frac1{76}\le\theta\le\theta_-$ and has a negative component again for larger $\theta$: the set of transaction costs at which a negative component occurs is not an interval. This is why the levels in Corollary~\ref{cor:LS} are defined as suprema, and why a scan of $\theta$, and not a bisection, is used for Figure~\ref{fig:threshold}(a).

\subsection{Individual strategies and unequal inventories}\label{sec:inventory}

By \eqref{eq:equilibrium}, the strategy of trader $i$ is $\bar X\bv+(X_i-\bar X)\bw$. If $X_i<\bar X$, the vector $\bw$ enters with a negative weight, so nonnegativity of $\bv$ and $\bw$ does not imply that all trades of trader $i$ have the sign of $X_i$.

\begin{proposition}\label{prop:inventory}
Let the vectors $\bv$ and $\bw$ of \eqref{eq:vw}, whose components sum to one, be nonnegative, and let the inventories $X_1,\dots,X_n$ have a positive average $\bar X$. Then the $k$th trade of trader $i$ in \eqref{eq:equilibrium} is nonnegative if and only if
\[
X_i\,w_k\ \ge\ \bar X\,(w_k-v_k) .
\]
If $w_k=0$ this always holds, and if $w_k>0$ it reads $X_i/\bar X\ge1-v_k/w_k$. Consequently, with
\[
\rho=\max\{1-v_k/w_k:\ w_k>0\},\qquad 0\le\rho\le1,
\]
all trades of all traders are nonnegative if and only if $\min_iX_i\ge\rho\,\bar X$. This holds in particular when all inventories are equal, and $\rho<1$ when $\bv$ is strictly positive.
\end{proposition}

\begin{proof}
The $k$th component of \eqref{eq:equilibrium} is $\bar X(v_k-w_k)+X_iw_k$. The remaining statements follow, since $\bw$ has a positive component. That $\rho\ge0$ holds because the numbers $v_k/w_k$ with $w_k>0$ have the weighted mean $\sum_{k:w_k>0}v_k\le1$ for the weights $w_k$, so that at least one of them is at most $1$.
\end{proof}

Proposition~\ref{prop:inventory} is a criterion for all trades of all traders to be sales when the average inventory is positive. If the average is negative, it applies to the inventories $-X_i$, and if $\bar X=0$, then $\boldsymbol\xi_i^*=X_i\bw$. For inventories of mixed signs the question is whether each trader trades in the direction of the trader's own liquidation: for $X_i\ne0$ this means $\operatorname{sgn}(X_i)\,[\bar Xv_k+(X_i-\bar X)w_k]\ge0$ for every $k$, and a trader with $X_i=0$ avoids round trips only if $\bar X(\bv-\bw)=0$.

So, at and above the critical levels, strategies are one-directional when the inventories are not too dispersed relative to their average, with a tolerance $\rho$ that depends on the grid and on $\theta$ and is computed from $\bv$ and $\bw$. Under the assumptions of Theorem~\ref{thm:positive} and for $n\ge2$, its strict part gives $\rho<1$ whenever $\theta>\theta^*_v$. The following example shows that the condition can fail.

\begin{figure}[t]
\centering
\includegraphics[width=\textwidth]{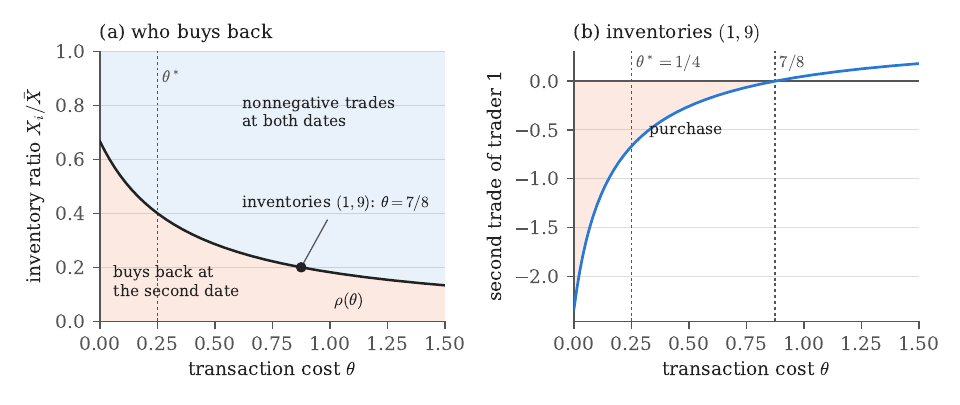}
\caption{Example~\ref{ex:inventory} for all $\theta$, from its exact formulas (a model illustration, not market data). (a) The curve is $\rho(\theta)=1/(\frac32+4\theta)$: a trader whose inventory is the fraction $X_i/\bar X$ of the average buys back at the second date below the curve and makes nonnegative trades at both dates on and above it; on the curve the second trade is zero. (b) The second trade of the trader with inventory $1$ against $9$; it is a purchase for $\theta<7/8$ and zero at $\theta=7/8$. The dotted line at $\theta^*=1/4$ is the critical level of the basis vectors.}
\label{fig:inventory}
\end{figure}

\begin{example}\label{ex:inventory}
Let $n=2$, $\gamma=0$, $G(t)=1/(1+t)$, $\T=\{0,1\}$ and $\theta=\theta^*=G(0)/4=1/4$. Then
\[
A_2=\begin{pmatrix}2&\frac12\\[2pt]1&2\end{pmatrix},\qquad
A_0=\begin{pmatrix}1&\frac12\\[2pt]0&1\end{pmatrix},\qquad
\bv=\Big(\frac35,\frac25\Big),\qquad \bw=\Big(\frac13,\frac23\Big),
\]
and $\rho=1-\frac{2/5}{2/3}=\frac25$. For the inventories $X_1=1$ and $X_2=9$ we have $\bar X=5$ and
\[
\boldsymbol\xi_1^*=5\bv-4\bw=\Big(\frac53,-\frac23\Big),\qquad \boldsymbol\xi_2^*=5\bv+4\bw=\Big(\frac{13}3,\frac{14}3\Big).
\]
The trader with the smaller inventory sells $5/3$ at the first date and buys back $2/3$ at the second, although both basis vectors are strictly positive and $\theta$ is at the critical level. This can be checked against the game directly, without the basis vectors: with $H=\Gamma+2\theta\,\Id$, which is positive definite, the two strategies satisfy the first-order conditions $H\boldsymbol\xi_1^*+\wt\Gamma\boldsymbol\xi_2^*=\frac{13}3\1$ and $H\boldsymbol\xi_2^*+\wt\Gamma\boldsymbol\xi_1^*=\frac{29}3\1$ of the two constrained quadratic minimisation problems. The example uses only the values $G(0)=1$ and $G(1)=1/2$, so it applies equally to the exponential kernel $G(t)=2^{-t}$. Thus also in the setting of \citet[Theorem 2.7]{SZ} the critical level concerns the vectors $\bv$ and $\bw$, and equilibrium strategies for unequal inventories of the same sign need not be buy-only or sell-only at and above it.

The buy-back is not confined to the critical level. On the same grid and for every $\theta\ge0$ one finds
\[
\bv=\frac{\big(1+2\theta,\ \tfrac12+2\theta\big)}{\tfrac32+4\theta},\qquad
\bw=\frac{\big(2\theta,\ \tfrac12+2\theta\big)}{\tfrac12+4\theta},\qquad
\rho=1-\frac{v_1}{w_1}=\frac{1}{\tfrac32+4\theta},
\]
so both vectors are nonnegative for every $\theta\ge0$, and for the inventories $1$ and $9$ the second trade of the first trader is
\[
5v_1-4w_1=\frac{\big(\tfrac12+2\theta\big)\big(4\theta-\tfrac72\big)}{\big(\tfrac32+4\theta\big)\big(\tfrac12+4\theta\big)},
\]
which is negative if and only if $\theta<7/8$. So this trader buys back for all $\theta\in[\frac14,\frac78)$, strictly above the critical level of the basis vectors. In general, by Proposition~\ref{prop:inventory}, a trader with $0<X_i<\bar X$ buys back at the second date if and only if $X_i/\bar X<\rho$, that is, if and only if $\theta<\frac14\big(\bar X/X_i-\frac32\big)$. Since $\rho>0$ for every $\theta$, no level of transaction costs makes the strategies one-directional for all positive inventories on this grid; for each fixed pair of positive inventories a finite level does. Figure~\ref{fig:inventory} and Table~\ref{tab:levels} summarise the example.
\end{example}

\begin{table}[t]
\centering
\begin{tabular}{p{0.66\textwidth}l}
\toprule
Requirement & Smallest $\theta$\\
\midrule
$\bv\ge0$ and $\bw\ge0$ on every time grid (Theorem~\ref{thm:positive}) & $\theta^*_v=\theta^*_w=1/4$\\
$\bv\ge0$ and $\bw\ge0$ on the grid $\{0,1\}$ & $0$\\
all trades of both traders are nonnegative, inventories $(1,9)$ & $7/8$\\
all trades of both traders are nonnegative, smaller inventory $r\bar X$, $0<r\le1$ & $\max\{0,\frac14(\frac1r-\frac32)\}$\\
\bottomrule
\end{tabular}
\caption{Levels of transaction costs in Example~\ref{ex:inventory} ($n=2$, $\gamma=0$, $G(0)=1$, $G(1)=1/2$, grid $\{0,1\}$).}
\label{tab:levels}
\end{table}

\section{Proofs}\label{sec:proofs}

Theorem~\ref{thm:positive} follows from Lemma~\ref{lem:pd} in Appendix~\ref{sec:pd} (positive definiteness), Lemma~\ref{lem:welldef} (invertibility), Lemma~\ref{lem:K} (the off-diagonal entries of $K$ are nonpositive) and Lemma~\ref{lem:Z} (a nonnegative null vector). Theorem~\ref{thm:oscillation} uses only the first rows of the differenced system (for $\bv$) or its last row (for $\bw$). The corollaries follow from these two theorems on two-point grids and on fine grids, and Theorem~\ref{thm:monotone} and Proposition~\ref{prop:exact} are proved directly by back-substitution. In short: Lemma~\ref{lem:pd} $\Rightarrow$ Lemma~\ref{lem:welldef}; Lemmas~\ref{lem:welldef}, \ref{lem:Z} and~\ref{lem:K} $\Rightarrow$ Theorem~\ref{thm:positive}; the boundary rows $\Rightarrow$ Theorem~\ref{thm:oscillation}; the backward recursion $\Rightarrow$ Theorem~\ref{thm:monotone} and Proposition~\ref{prop:exact}. Readers interested only in where the critical levels come from can read Lemma~\ref{lem:K} and the proof of Theorem~\ref{thm:oscillation}.

Throughout, $\T=\{t_0<\dots<t_N\}$ is fixed, $h_i=t_{i+1}-t_i$, and $T_\T$ denotes the symmetric tridiagonal matrix that acts on a vector $m=(m_0,\dots,m_N)^\top$ by
\begin{equation}\label{eq:T}
\begin{aligned}
(T_\T m)_i&=\frac{m_i-m_{i-1}}{h_{i-1}}-\frac{m_{i+1}-m_i}{h_i}\qquad(1\le i\le N-1),\\
(T_\T m)_0&=-\frac{m_1-m_0}{h_0},\qquad (T_\T m)_N=\frac{m_N-m_{N-1}}{h_{N-1}} .
\end{aligned}
\end{equation}
In the interior, $(T_\T m)_i$ is the difference between the slopes of $m$ to the left and to the right of $t_i$. The matrix $T_\T$ is the Laplacian of the path with edge weights $1/h_i$: it is symmetric, $T_\T\1=0$, and $T_\T m=0$ only if $m$ is constant.

\subsection{Preliminaries}

\begin{lemma}\label{lem:welldef}
Let $t\mapsto G(|t|)$ be strictly positive definite, $\varphi$ nonnegative and nondecreasing, $\gamma,\theta\ge0$ and $c\ge0$. Then $A_c$ is invertible and $\1^\top A_c^{-1}\1>0$.
\end{lemma}

\begin{proof}
Since $\wt\Gamma+\wt\Gamma^\top=\Gamma$, the symmetric part of $A_c$ is $\frac{c+1}{2}\Gamma+\gamma\Phi+2\theta\,\Id$. The matrix $\Gamma$ is positive definite, and $\Phi$ is positive semidefinite because $\Phi=\varphi(t_0)\1\1^\top+\sum_{k=1}^N(\varphi(t_k)-\varphi(t_{k-1}))e^{(k)}(e^{(k)})^\top$, where $e^{(k)}$ is the indicator vector of $\{k,\dots,N\}$. Hence $x^\top A_cx>0$ for $x\neq0$, so $A_c$ is invertible, and $x=A_c^{-1}\1$ satisfies $\1^\top x=x^\top A_c x>0$.
\end{proof}

\begin{lemma}\label{lem:Z}
Let $K$ be a real square matrix with $K_{ij}\le0$ for $i\ne j$ and with all column sums equal to zero. Then there is a vector $x\ne0$ with nonnegative components and $Kx=0$.
\end{lemma}

\begin{proof}
We use induction on the size $m$ of $K$, with rows and columns indexed by $1,\dots,m$. For $m=1$ the column condition gives $K=0$, and $x=1$ will do. Let $m\ge2$. The diagonal entries satisfy $K_{jj}=-\sum_{i\neq j}K_{ij}\ge0$. If $K_{mm}=0$, the entries of column $m$ are nonpositive and sum to zero, so column $m$ vanishes and $x=e_m$ will do. Otherwise $d=K_{mm}>0$, and we eliminate the last variable: let $K'$ be the $(m-1)\times(m-1)$ matrix with entries $K'_{ij}=K_{ij}-K_{im}K_{mj}/d$. For $i\neq j$ we have $K'_{ij}\le K_{ij}\le0$, because $K_{im}K_{mj}\ge0$; and for $j<m$,
\[
\sum_{i<m}K'_{ij}=-K_{mj}-\frac{(-d)\,K_{mj}}{d}=0 .
\]
By induction there is a vector $y\ge0$, $y\ne0$, with $K'y=0$. Put $x_i=y_i$ for $i<m$ and $x_m=-\frac1d\sum_{j<m}K_{mj}y_j$, which is nonnegative. Row $m$ of $Kx$ vanishes by the choice of $x_m$, and for $i<m$ we get $(Kx)_i=\sum_{j<m}K_{ij}y_j+K_{im}x_m=(K'y)_i=0$.
\end{proof}

Lemma~\ref{lem:Z} is a form of the Perron--Frobenius theorem; see \citet[Chapter 6]{BP} for the theory of such matrices. In probabilistic terms, $-K^\top$ is the generator of a continuous-time Markov chain on $\{0,\dots,N\}$ that jumps from $j$ to $i$ at rate $-K_{ij}$, and $x$ is a stationary measure; here $-K^\top$ is a generator in the row convention (its rows sum to zero), and $x$ is its stationary distribution written as a column vector. The lemma asserts existence only. It assumes no irreducibility, and it does not say that the null vector is unique up to a factor or that the chain is ergodic; in the proof of Theorem~\ref{thm:positive} uniqueness comes from the invertibility of $A_c$.

\subsection{The differenced system}

Let $K=T_\T A_c$. The $j$th column of $K$ is $T_\T$ applied to the $j$th column of $A_c$, and by \eqref{eq:Ac} that column is the vector
\begin{equation}\label{eq:column}
m^{(j)}_k=\begin{cases}
G(t_j-t_k)+\gamma\varphi(t_k), & k<j,\\
D_c+\gamma\varphi(t_j), & k=j,\\
c\,G(t_k-t_j)+\gamma\varphi(t_j), & k>j.
\end{cases}
\end{equation}

\begin{lemma}\label{lem:K}
Let $G$ be nonnegative, convex and nonincreasing on $[0,\infty)$, let $\varphi$ be nondecreasing and convex on $[t_0,t_N]$, and let $\gamma\ge0$, $c\ge0$. If $D_c\ge\max(1,c)\,G(0)$, then every off-diagonal entry of $K=T_\T A_c$ is nonpositive.
\end{lemma}

\begin{proof}
Since $K$ is linear in $A_c$, we treat the contributions of $G$ and of $\gamma\varphi$ to \eqref{eq:column} separately, and we write $K=K^G+\gamma K^\varphi$. For $N=1$ there are no interior rows, and only the formulas for the rows $0$ and $N$ below are used. We use the following property of a convex function $f$: for $x<y<z$ the slope of $f$ over $[x,y]$ is at most its slope over $[y,z]$.

\emph{The contribution of $\varphi$.} Here $m_k=\varphi(t_k\wedge t_j)$. For $i>j$ the entries $m_{i-1},m_i,m_{i+1}$ that enter $(T_\T m)_i$ are all equal to $\varphi(t_j)$, also when $i=N$, so $K^\varphi_{ij}=0$. For $1\le i<j$ they are $\varphi(t_{i-1}),\varphi(t_i),\varphi(t_{i+1})$, and $K^\varphi_{ij}$ is the slope of $\varphi$ over $[t_{i-1},t_i]$ minus its slope over $[t_i,t_{i+1}]$, which is nonpositive by convexity. For $i=0<j$ we get $K^\varphi_{0j}=-(\varphi(t_1)-\varphi(t_0))/h_0\le0$ because $\varphi$ is nondecreasing.

\emph{The contribution of $G$, away from the diagonal.} Let $|i-j|\ge2$. If $1\le i\le j-2$, the three entries are $f(t_{i-1}),f(t_i),f(t_{i+1})$ for $f(t)=G(t_j-t)$, which is convex on $(-\infty,t_j]$, so $K^G_{ij}\le0$. If $i=0\le j-2$, then $K^G_{0j}=-(G(t_j-t_1)-G(t_j-t_0))/h_0\le0$ because $G$ is nonincreasing. If $j+2\le i\le N-1$, the same argument applies to $f(t)=c\,G(t-t_j)$, which is convex on $[t_j,\infty)$, and if $i=N\ge j+2$, then $K^G_{Nj}=c\,\big(G(t_N-t_j)-G(t_{N-1}-t_j)\big)/h_{N-1}\le0$.

\emph{The contribution of $G$, next to the diagonal.} Let first $j=i+1$. For $i=0$ we have $K^G_{01}=-(D_c-G(h_0))/h_0\le0$, since $D_c\ge G(0)\ge G(h_0)$. For $1\le i\le N-1$,
\[
K^G_{i,i+1}=\frac{G(h_i)-G(h_{i-1}+h_i)}{h_{i-1}}-\frac{D_c-G(h_i)}{h_i}.
\]
Convexity of $G$ at the points $0<h_i<h_i+h_{i-1}$ gives $\big(G(h_i)-G(h_{i-1}+h_i)\big)/h_{i-1}\le\big(G(0)-G(h_i)\big)/h_i$, and therefore
\begin{equation}\label{eq:upper}
K^G_{i,i+1}\le-\frac{D_c-G(0)}{h_i}\le0 .
\end{equation}
Let now $j=i-1$. For $i=N$ we have $K^G_{N,N-1}=(c\,G(h_{N-1})-D_c)/h_{N-1}\le0$, since $D_c\ge c\,G(0)$. For $1\le i\le N-1$,
\[
K^G_{i,i-1}=\frac{c\,G(h_{i-1})-D_c}{h_{i-1}}+\frac{c\,\big(G(h_{i-1})-G(h_{i-1}+h_i)\big)}{h_i},
\]
and convexity at $0<h_{i-1}<h_{i-1}+h_i$ gives $\big(G(h_{i-1})-G(h_{i-1}+h_i)\big)/h_i\le\big(G(0)-G(h_{i-1})\big)/h_{i-1}$, so that
\begin{equation}\label{eq:lower}
K^G_{i,i-1}\le-\frac{D_c-c\,G(0)}{h_{i-1}}\le0 .
\end{equation}
\end{proof}

The inequalities \eqref{eq:upper} and \eqref{eq:lower} show where the critical level comes from. The entry of $K$ above the diagonal is nonpositive when $D_c\ge G(0)$ and the entry below it when $D_c\ge c\,G(0)$; by \eqref{eq:Ac} the two conditions together read $\theta\ge|c-1|G(0)/4$.

\subsection{Proof of Theorem~\ref{thm:positive}}

\begin{proof}
For a convex, nonincreasing, nonconstant kernel the matrix $\Gamma$ is positive definite by Lemma~\ref{lem:pd}, and this is all that the proof of Lemma~\ref{lem:welldef} uses: $A_c$ is invertible and $x=A_c^{-1}\1$ satisfies $\1^\top x>0$. Let $K=T_\T A_c$. Then $Kx=T_\T\1=0$. If $Ky=0$, then $A_cy$ is a constant vector, so $y$ is a multiple of $x$; the kernel of $K$ is therefore spanned by $x$. The column sums of $K$ vanish because $\1^\top T_\T=0$. The hypothesis $\theta\ge|c-1|G(0)/4$ is equivalent to $D_c\ge\max(1,c)G(0)$, so the off-diagonal entries of $K$ are nonpositive by Lemma~\ref{lem:K}. Lemma~\ref{lem:Z} provides a nonzero, nonnegative $y$ with $Ky=0$. Hence $x=\kappa y$ for some real $\kappa$, and $\kappa>0$ because $\1^\top x>0$ and $\1^\top y>0$. Parts (a) and (b) are the cases $c=n$ and $c=0$.

\emph{Strict positivity.} Let $\theta>|c-1|G(0)/4$, that is, $D_c>\max(1,c)G(0)$. Then the entries of $K$ next to the diagonal are strictly negative: the contribution of $\gamma\varphi$ to them is nonpositive, and the contribution of $G$ is negative by \eqref{eq:upper} and \eqref{eq:lower} in the interior rows and by the formulas $K^G_{01}=-(D_c-G(h_0))/h_0$ and $K^G_{N,N-1}=(cG(h_{N-1})-D_c)/h_{N-1}$ in the rows $0$ and $N$. Suppose that $x_i=0$ for some $i$. In row $i$ of $Kx=0$ the diagonal term vanishes and all other terms $K_{ij}x_j$ are nonpositive, so each of them vanishes. Since $K_{i,i-1}<0$ and $K_{i,i+1}<0$, the neighbouring components $x_{i-1}$ and $x_{i+1}$ vanish, as far as they exist. Repeating the argument gives $x=0$, which contradicts $\1^\top x>0$.
\end{proof}

\subsection{Proof of Theorem~\ref{thm:oscillation}}

\begin{proof}
By Lemma~\ref{lem:welldef} the vectors $\bv$ and $\bw$ are well defined, and their components sum to one.

(a) Write $A=A_n$ and $D=D_n$, so that $A\bv=\lambda\1$ with $\lambda>0$, and suppose that all components of $\bv$ are nonnegative. Subtracting row $0$ of this system from row $1$ gives
\begin{multline*}
\big(nG(h_0)-D\big)v_0+\Big(D-G(h_0)+\gamma\big(\varphi(t_1)-\varphi(t_0)\big)\Big)v_1\\
+\sum_{j\ge2}\Big(G(t_j-t_1)-G(t_j-t_0)+\gamma\big(\varphi(t_1)-\varphi(t_0)\big)\Big)v_j=0 .
\end{multline*}
Up to the factor $-h_0$ this is row $0$ of $T_\T A\bv=0$. The first coefficient is positive by hypothesis, and the others are nonnegative because $D\ge G(0)\ge G(h_0)$ and because $G$ is nonincreasing and $\varphi$ nondecreasing. Hence $v_0=0$. We show by induction that $v_k=0$ for all $k$, which contradicts $\1^\top\bv=1$. Suppose $v_0=\dots=v_k=0$ for some $k\ge0$. Subtracting row $0$ from row $k+1$ and using $v_j=0$ for $j\le k$ gives
\begin{multline*}
\Big(D-G(t_{k+1}-t_0)+\gamma\big(\varphi(t_{k+1})-\varphi(t_0)\big)\Big)v_{k+1}\\
+\sum_{j\ge k+2}\Big(G(t_j-t_{k+1})-G(t_j-t_0)+\gamma\big(\varphi(t_{k+1})-\varphi(t_0)\big)\Big)v_j=0 .
\end{multline*}
The coefficients in the sum are nonnegative, and the coefficient of $v_{k+1}$ is positive because $n\ge2$ and $G(0)>0$ give $D\ge\frac32G(0)>G(0)$. Hence $v_{k+1}=0$.

(b) Let $K=T_\T A_0$, so that $K\bw=0$. For $c=0$ the column \eqref{eq:column} is constant below the diagonal: $m^{(j)}_k=\gamma\varphi(t_j)$ for $k>j$. Hence $K_{ij}=0$ for $j\le i-2$, and
\[
K_{i,i-1}=-\frac{D_0}{h_{i-1}}\quad(1\le i\le N),\qquad
h_{N-1}K_{NN}=D_0+\gamma\big(\varphi(t_N)-\varphi(t_{N-1})\big)-G(h_{N-1}).
\]
Row $N$ of $K\bw=0$ therefore reads
\[
D_0\,w_{N-1}=\Big(D_0+\gamma\big(\varphi(t_N)-\varphi(t_{N-1})\big)-G(h_{N-1})\Big)\,w_N ,
\]
and the factor on the right is negative by hypothesis, while $D_0>0$. If $w_N=0$, then $w_{N-1}=0$, and rows $N-1,N-2,\dots,1$ of $K\bw=0$, in which the only entry to the left of the diagonal is $K_{i,i-1}\ne0$, give successively $w_{N-2}=\dots=w_0=0$, a contradiction. Hence $w_N\ne0$, and $w_{N-1}$ has the opposite sign.
\end{proof}

\subsection{Proofs of the corollaries}

\begin{proof}[Proof of Corollary~\ref{cor:SZ}]
That (b) implies (a) and (c) is Theorem~\ref{thm:positive}. Conversely, let $\theta<G(0)/4$. Since $G$ is continuous at $0$, the two-point grid $\{0,h\}$, which is equidistant with $N=1$ and $T=h$, satisfies the conditions of Theorem~\ref{thm:oscillation}(a) with $n=2$ and of Theorem~\ref{thm:oscillation}(b) for all sufficiently small $h>0$. Hence (a) and (c) both fail.
\end{proof}

\begin{proof}[Proof of Corollary~\ref{cor:LS}]
The upper bounds are Theorem~\ref{thm:positive}. By Theorem~\ref{thm:oscillation}(a), $\bv$ has a negative component on $\T_N$ whenever $2\theta<nG(T/N)-\frac{n+1}{2}G(0)$, that is, whenever $\theta<\theta^*_v-\frac n2\big(G(0)-G(T/N)\big)$. If the right-hand side is positive, taking the supremum over these $\theta\ge0$ gives the lower bound for $\theta_v(n,N,\gamma)$; otherwise the lower bound is $0$ and there is nothing to prove. By Theorem~\ref{thm:oscillation}(b), $\bw$ has a negative component on $\T_N$ whenever $2\theta<G(T/N)-\frac12G(0)-\gamma\big(\varphi(T)-\varphi(T-T/N)\big)$, which gives the lower bound for $\theta_w(N,\gamma)$ in the same way. As $N\to\infty$, the lower bounds tend to $\theta^*_v$ and $\theta^*_w$, because $G$ is continuous at $0$ and $\varphi$ is continuous at $T$. No monotonicity of the levels in $N$ is used.
\end{proof}

\subsection{Proof of Theorem~\ref{thm:monotone}}

\begin{proof}
Write $A=\Gamma^{\gamma,\theta}-\wt\Gamma$ and $d=G(0)/2+2\theta>0$, so that $A$ has the entries $G(t_j-t_i)+\gamma\varphi(t_i)$ above the diagonal, $d+\gamma\varphi(t_i)$ on it and $\gamma\varphi(t_j)$ below it. Let $x$ be a vector such that $Ax$ is a constant vector. Subtracting row $i+1$ of $Ax$ from row $i$ gives, for $0\le i\le N-1$ and with $\Delta_i=\varphi(t_{i+1})-\varphi(t_i)\ge0$,
\begin{equation}\label{eq:wrec}
d\,x_i=\big(d-G(h_i)+\gamma\Delta_i\big)\,x_{i+1}+\sum_{j\ge i+2}\big(G(t_j-t_{i+1})-G(t_j-t_i)+\gamma\Delta_i\big)\,x_j .
\end{equation}
By \eqref{eq:step} the coefficient of $x_{i+1}$ is nonnegative, and the remaining coefficients are nonnegative because $G$ is nonincreasing and $\Delta_i\ge0$. By induction from $i=N-1$ downwards, $x_i=\alpha_ix_N$ with numbers $\alpha_i\ge0$ that do not depend on $x$, and $\alpha_N=1$; if the inequalities in \eqref{eq:step} are strict, then $\alpha_i\ge(d-G(h_i)+\gamma\Delta_i)\alpha_{i+1}/d>0$ for all $i$. Row $N$ of $Ax$ equals
\[
\Big(d+\gamma\varphi(t_N)+\gamma\sum_{j<N}\varphi(t_j)\alpha_j\Big)\,x_N ,
\]
and the factor in front of $x_N$ is positive. Hence $Ax=0$ implies $x_N=0$ and then $x=0$, so $A$ is invertible; and $Ax=\1$ implies $x_N>0$ and then $x_i=\alpha_ix_N\ge0$ for all $i$, with strict inequality if all $\alpha_i$ are positive. Finally, if $\theta\ge G(0)/4$, then $d\ge G(0)\ge G(h_i)$, so \eqref{eq:step} holds on every grid.
\end{proof}

\begin{proof}[Proof of Proposition~\ref{prop:exact}]
(a) The assumption on the last step and $d+\gamma\Delta_{N-1}\ge G(h_{N-1})$ give $G(h_i)-\gamma\Delta_i\le G(h_{N-1})-\gamma\Delta_{N-1}\le d$ for all $i$, which is \eqref{eq:step}, and Theorem~\ref{thm:monotone} applies. (b) The proof of Theorem~\ref{thm:oscillation}(b) uses of $\bw$ only that $A_0\bw$ is a nonzero constant vector and that $D_0=d>0$. It therefore applies to every solution $x$ of $A_0x=\1$: row $N$ of $T_\T A_0x=0$ reads $d\,x_{N-1}=\big(d+\gamma\Delta_{N-1}-G(h_{N-1})\big)x_N$ with a negative factor on the right, and $x_N=0$ would force $x=0$. The formula for the level follows from (a) and (b), since $d=G(0)/2+2\theta$. On an equidistant grid with $\varphi(t)=a+bt$ all the numbers $G(h_i)-\gamma\Delta_i$ are equal to $G(h)-\gamma bh$.
\end{proof}

\subsection{Proof of Proposition~\ref{prop:counter}}

\begin{proof}
\emph{Positive definiteness.} We write $\hat\rho(t)=\int_{\R}e^{\mathrm i t\omega}\rho(\omega)\,d\omega$ for the Fourier transform of an integrable function or of a finite measure $\rho$. The function $t\mapsto(9/10)^{|t|}=e^{-\lambda|t|}$, $\lambda=\log(10/9)$, is the Fourier transform of a Cauchy density, which is strictly positive, and $1+\cos(2\pi t/3)$ is the Fourier transform of the measure $\delta_0+\frac12\delta_{2\pi/3}+\frac12\delta_{-2\pi/3}$. Their product $G_1(|t|)$ is the Fourier transform of the convolution, a strictly positive integrable density. Likewise $1/(1+t^2)$ is the Fourier transform of $\frac12e^{-|\omega|}$. A function that is the Fourier transform of a strictly positive integrable density $\rho$ is strictly positive definite, since $\sum_{i,j}x_ix_jG(|t_i-t_j|)=\int\big|\sum_ix_ie^{\mathrm i t_i\omega}\big|^2\rho(\omega)\,d\omega$ and a nontrivial trigonometric sum has only isolated zeros.

\emph{Part} (i). On the grid $\{0,1,2,3\}$ the kernel takes the values $G_1(0)=2$, $G_1(1)=\frac9{20}$, $G_1(2)=\frac{81}{200}$ and $G_1(3)=\frac{729}{500}$, and $d=G_1(0)/2+2\theta=2$. With $u_j$ the $(3-j)$th component of $(\Gamma^{0,\theta}-\wt\Gamma)^{-1}\1$, back-substitution in $2u_j+\sum_{k=1}^jG_1(k)u_{j-k}=1$ gives
\[
u_0=\frac12,\qquad u_1=\frac{31}{80},\qquad u_2=\frac{997}{3200},\qquad u_3=-\frac{1673}{128000},
\]
and the sum of these four numbers is $151807/128000$. Normalising gives the vector in the statement.

\emph{Part} (ii). The entries of $\Gamma^{0,\theta}+\wt\Gamma$ are rational, and the stated values were obtained by Gaussian elimination in exact rational arithmetic; see Section~\ref{sec:code}.
\end{proof}

\section{Remarks and open questions}\label{sec:remarks}

\begin{remark}[The equilibrium as a stationary distribution]
For convex $G$ and $\theta$ at or above the critical level, the proof of Theorem~\ref{thm:positive} exhibits $\bv$ and $\bw$ as stationary distributions of explicit Markov chains on the time grid. For $\gamma=0$ and away from the diagonal and the two boundary rows, the jump rates are differences of adjacent slopes of $G$, weighted by $n$ for jumps to later grid points in the case of $\bv$; next to the diagonal they are bounded below by the terms $(D_c-G(0))/h_i$ and $(D_c-cG(0))/h_{i-1}$ of \eqref{eq:upper} and \eqref{eq:lower}. We have not pursued this interpretation further.
\end{remark}

\begin{remark}[Beyond convex kernels]\label{rem:smooth}
A convex, nonincreasing, nonconstant kernel has a negative right derivative at the origin. For nonincreasing kernels with $G'(0+)=0$, which are therefore not convex near the origin, numerical experiments suggest that $\bv$ has no critical level at all. The single-trader counterpart at $\theta=0$ is known: by \citet[Proposition 3]{ASS} a failure of convexity near the origin leads to optimal strategies that change sign, and the first two kernels of Table~\ref{tab:scan} are their Examples 4 and 5. Table~\ref{tab:scan} reports, for three such kernels, for $n=2$, $\gamma=0$ and for $\theta=m\,\theta^*$, the first equidistant grid of $[0,2]$ among $N\in\{4,8,\dots,256\}$ on which $\bv$ has a negative component. From $\theta=2\theta^*$ on, the grid size needed doubles when $\theta$ doubles, and in each run the most negative component belongs to a trade early in the interval, at a time between $0.15$ and $0.3$. These computations use double precision and are evidence, not proof. The script \texttt{numerical\_reliability.py} solves again every linear system of these computations and records the normwise backward residual $\eta=\|A_cx-\1\|_\infty/(\|A_c\|_\infty\|x\|_\infty+1)$, the condition number $\kappa$ of $A_c$ in the maximum norm, and the product $\eta\kappa$, which bounds the relative error of the computed solution up to a factor of about two. Each of the following bounds refers to the set of systems named with it, and the values are those of one run (Python 3.13.3, NumPy 2.2.6, Windows on x86-64); residuals in double precision can differ in their last digits on another platform. For the $13$ systems behind the numerical entries of Table~\ref{tab:scan}: $\eta\le6\cdot10^{-17}$ and $\kappa\le172$. For the $99$ systems that the scan of Table~\ref{tab:scan} solves, which stops at the first grid with a negative component: $\eta\le1.6\cdot10^{-16}$ and $\kappa\le172$. For all $126$ combinations of kernel, cost and grid size in the range of Table~\ref{tab:scan}, including grids finer than a first detection: $\eta\le1.6\cdot10^{-16}$, $\kappa\le761$ and $\eta\kappa\le7\cdot10^{-15}$; in these $126$ systems the smallest component is either below $-4.6\cdot10^{-5}$ or above $3\cdot10^{-4}$, far from the tolerance $10^{-12}$. For the $16\,678$ systems solved for Figure~\ref{fig:threshold}(a), that is, $2041$ scan points for each of the eight grids and $50$ bisection steps for each of the seven grids with a sign change: $\eta\le1.8\cdot10^{-16}$, $\kappa\le1.16\cdot10^{5}$ and $\eta\kappa\le2\cdot10^{-11}$, the largest values occurring at $\theta=0$ on the finest grid; for the $350$ systems of the bisections, which lie within one scan step of the computed levels, $\eta\le6\cdot10^{-17}$ and $\kappa\le720$. For the kernel $1/(1+t^2)$ the sign of the smallest component was confirmed in exact rational arithmetic in three of these systems, one with a negative component and two without. A small residual alone would not guarantee the sign for an ill-conditioned system, which is why the condition numbers are reported. These diagnostics concern the systems that were solved. They are not interval arithmetic, and they do not exclude a negative component on a grid, or at a cost, that was not evaluated.
\end{remark}

\begin{table}[ht]
\centering
\begin{tabular}{lcccccc}
\toprule
$\theta/\theta^*$ & 1 & 2 & 4 & 8 & 16 & 32\\
\midrule
$1/(1+t^2)$ & 8 & 64 & 128 & 256 & none & none\\
$e^{-t^2}$ & 8 & 32 & 64 & 128 & 256 & none\\
$e^{-t}(1+t)$ & 8 & 64 & 128 & 256 & none & none\\
\bottomrule
\end{tabular}
\caption{Smallest number of steps $N\in\{4,8,16,32,64,128,256\}$ for which $\bv$ ($n=2$, $\gamma=0$) has a component below $-10^{-12}$ on the equidistant grid of $[0,2]$ with $N$ steps and $N+1$ trading dates. All three kernels have $G(0)=1$, so that $\theta^*=1/4$. ``None'' means that no such $N$ was found in this range; it is not a statement about finer grids. Double-precision computation.}
\label{tab:scan}
\end{table}

\begin{question}
Let $n=2$ and $\gamma=0$. Let $G:[0,\infty)\to[0,\infty)$ be nonincreasing and nonconstant, with $t\mapsto G(|t|)$ strictly positive definite and with right derivative $G'(0+)=0$. Is it true that for every $\theta\ge0$ there is a time grid on which $\bv$ has a negative component?
\end{question}

\begin{question}\label{q:which}
For which kernels does the conclusion of Theorem~\ref{thm:positive} hold? Numerical experiments suggest that convexity may not be necessary. For $n=2$ and $\gamma=0$, the kernel $G(t)=e^{-t}\big(1+a\cos(10t)\big)$ with $a=0.15$, which is neither convex nor monotone and has $G(0)=1+a$, produced in double precision no negative components of $\bv$ or $\bw$ at $\theta=G(0)/4$ on the equidistant grids with $N\in\{2,3,5,8,13,21,34,55,89,144\}$ steps and horizons $T\in\{0.2,0.5,1,2,5\}$, whereas $a=0.3$ produced negative components of both. Not finding a negative component on these grids does not prove nonnegativity on all grids. For $\bw$ on equidistant grids the question asks for which sequences $(a_k)$ the partial sums of the coefficients of $1/\big(d+\sum_{k\ge1}a_kz^k\big)$ are nonnegative; we know of no characterisation.
\end{question}

\section{Verification code}\label{sec:code}

The script \texttt{verify.py}, available in the companion repository, uses only the Python standard library and exact rational arithmetic. It reproduces the two counterexamples of Proposition~\ref{prop:counter}; checks on several hundred random instances (random grids, random convex piecewise linear and power-law kernels, $c\in\{0,1,2,3,5,8\}$, with and without risk aversion, at the critical level and above) that the off-diagonal entries of $K$ are nonpositive, that its column sums vanish and that $A_c^{-1}\1\ge0$; checks Theorem~\ref{thm:monotone} on random monotone kernels, with and without risk aversion; reproduces the example after Theorem~\ref{thm:positive} in which $\varphi$ is not convex; checks on random instances that the hypotheses of Theorem~\ref{thm:oscillation} produce a negative component; checks the strict part of Theorem~\ref{thm:positive}, the step condition \eqref{eq:step} and Proposition~\ref{prop:exact} on random instances, including irregular grids; and reproduces Example~\ref{ex:inventory}, including its closed forms for a range of rational values of $\theta$. The exact values in Proposition~\ref{prop:counter}, in the example after Theorem~\ref{thm:positive} and in Example~\ref{ex:inventory} were also reproduced with a computer algebra system in a separate AI-assisted check of the manuscript before submission. The script \texttt{verify.py} also checks Algorithm~1 against Gaussian elimination, the two-date example after Algorithm~1 in which the normalisation fails, the positivity of the normalising sum under \eqref{eq:step}, the values of $\theta_w(N,\gamma)$ in Section~\ref{sec:exact}, and the example on the grid $\{0,\frac1{10},1\}$. These are checks of finitely many instances; they support the proofs and do not replace them. The script \texttt{symbolic\_checks.py} rederives the examples symbolically. The file \texttt{explore\_float.py} produces Table~\ref{tab:scan}, \texttt{numerical\_reliability.py} reports residuals and condition numbers for the double-precision computations, and \texttt{make\_figures.py} produces Figures~\ref{fig:equilibrium}, \ref{fig:threshold} and~\ref{fig:inventory}. That check also used a script of its own, written independently of ours and using only exact rational arithmetic; this script is not part of the companion repository.

\paragraph{Formal verification.} Specified components of the results are formalised, under the hypotheses listed here. The following statements have been formalised and checked in the proof assistant Lean~4 \citep{Lean4}, version 4.36.0-rc2, with the Mathlib library \citep{Mathlib} at the matching release; the Lean files, build instructions and a table that maps each result of this paper to its formal statement are in the companion repository.
\begin{itemize}
\item Theorem~\ref{thm:positive}, nonnegativity, for every grid and all $c\ge0$, $\gamma\ge0$, \emph{with the invertibility of $A_c$ as a hypothesis}.
\item Theorem~\ref{thm:oscillation}(a) and (b), stated for every solution of $A_cx=\1$, so that neither invertibility nor positive definiteness is assumed.
\item Theorem~\ref{thm:monotone}, with the step condition \eqref{eq:step}, including the invertibility of the matrix; and Proposition~\ref{prop:exact}(a) and (b).
\item Corollary~\ref{cor:SZ}; for $\bw$ no additional invertibility assumption is imposed, and for $\bv$ invertibility is a hypothesis. Corollary~\ref{cor:LS} in the form: at and above the levels both vectors are nonnegative on every $\T_N$ (with the same hypothesis for $\bv$), and below them a negative component appears on $\T_N$ for all sufficiently large $N$. The displayed bounds are not formalised separately.
\item Lemmas~\ref{lem:Z} and~\ref{lem:K}, and the exact values in Proposition~\ref{prop:counter} and Example~\ref{ex:inventory}, including the formula of Example~\ref{ex:inventory} for every $\theta\ge0$ and the equivalence with $\theta<7/8$; and the equivalence in Proposition~\ref{prop:inventory}.
\end{itemize}
The companion repository contains the complete log of a build from a clean project state, with the versions of Lean and Mathlib and the axioms reported for each theorem. ``Clean'' refers to the state from which every module was rebuilt; the log contains style and linter warnings and no errors. The build was run by the first author and has not been repeated independently.
The following are proved in this paper by hand and are not formalised: Lemma~\ref{lem:pd} and Lemma~\ref{lem:welldef}, that is, the positive definiteness of convex kernels and the invertibility of $A_c$ that follows from it; the positive definiteness of the two kernels in Proposition~\ref{prop:counter}; the strict positivity statements in Theorems~\ref{thm:positive} and~\ref{thm:monotone}; and the statements about $\rho$ in Proposition~\ref{prop:inventory}, which are elementary. The formal development contains no unfinished proofs, and its theorems depend on no axioms other than the three standard ones of Lean and Mathlib (propositional extensionality, the axiom of choice and quotient soundness). In the formal statements, the invertibility of a matrix is expressed as injectivity ($A_cy=0$ only for $y=0$), and the conclusions are stated for every solution $x$ of $A_cx=\1$; no inverse matrix is constructed. That a solution exists is then a fact of finite-dimensional linear algebra, which this paper uses and which is not part of the formal development. Likewise the vectors $\bv$ and $\bw$ are the solution $x$ divided by $\1^\top x$, and the formal statements concern the signs of the components of $x$; that $\1^\top x>0$ is Lemma~\ref{lem:welldef}, and it is evident when $x$ is nonnegative and not zero. A formal proof certifies the formal statement. That the formal definitions of the matrix $A_c$, of the grid and of the hypotheses agree with those of this paper has to be checked by reading them; they are short, and the table in the companion repository lists them. The formal proofs use Lemma~\ref{lem:Z} in the form given above, which avoids the limit argument of the Perron--Frobenius theory.

\appendix
\section{Positive definiteness of convex kernels}\label{sec:pd}

\begin{lemma}\label{lem:pd}
Let $G:[0,\infty)\to[0,\infty)$ be convex, nonincreasing and nonconstant. Then for all distinct real numbers $t_0,\dots,t_N$ the matrix $\Gamma=\big(G(|t_i-t_j|)\big)_{i,j}$ is positive definite: $a^\top\Gamma a>0$ for every $a\in\R^{N+1}$ with $a\ne0$.
\end{lemma}

\begin{proof}
A convex function on $[0,\infty)$ is continuous on $(0,\infty)$, and $G(0+)\le G(0)$. Let $H(0)=G(0+)$ and $H(t)=G(t)$ for $t>0$, and let $J=G(0)-G(0+)\ge0$. Then $H$ is continuous, convex and nonincreasing, and $\Gamma=\Gamma_H+J\,\Id$, where $\Gamma_H$ is the matrix of $H$.

Let $\ell=\lim_{t\to\infty}H(t)\ge0$. The right derivative $H'_+$ is nondecreasing and nonpositive on $(0,\infty)$, and it tends to $0$ at infinity, because otherwise $H$ would become negative. Let $\mu$ be the measure on $(0,\infty)$ with $\mu((u,\infty))=-H'_+(u)$ for $u>0$. Integrating over $u\in(t,\infty)$ and using Tonelli's theorem, we get, first for $t>0$ and then for $t=0$ by continuity,
\[
H(t)-\ell=\int_t^\infty\mu((u,\infty))\,du=\int_{(0,\infty)}(s-t)^+\,\mu(ds),\qquad t\ge0 .
\]
For $s>0$ the tent function is a Gram kernel: $(s-|t_i-t_j|)^+$ is the length of the intersection of the intervals $[t_i,t_i+s]$ and $[t_j,t_j+s]$, that is, $\int_{\R}\ind_{[t_i,t_i+s]}(u)\ind_{[t_j,t_j+s]}(u)\,du$. Hence
\begin{equation}\label{eq:gram}
a^\top\Gamma_Ha=\ell\Big(\sum_ia_i\Big)^2+\int_{(0,\infty)}\int_{\R}\Big(\sum_ia_i\ind_{[t_i,t_i+s]}(u)\Big)^2du\,\mu(ds)\ \ge0 .
\end{equation}
Let $a\ne0$, and let $t_m$ be the smallest of the dates $t_i$ with $a_i\ne0$. For $u$ in a short interval to the right of $t_m$, shorter than $s$ and than the distance from $t_m$ to the other dates, the sum in \eqref{eq:gram} equals $a_m$. So the inner integral is positive for every $s>0$. If $H$ is nonconstant, then $\mu\ne0$, and \eqref{eq:gram} gives $a^\top\Gamma_Ha>0$. If $H$ is constant, then $J>0$ because $G$ is nonconstant, and $a^\top\Gamma a\ge J|a|^2>0$.
\end{proof}

The representation of $H$ as a mixture of tent functions is the one that underlies P\'olya's criterion \citep{Polya}. The constant kernel without a jump is excluded: its matrix $\ell\,\1\1^\top$ is singular.

\section*{Declarations}

\textbf{Data and code availability.} No market data or other empirical data were used. The verification scripts, the scripts that produce every numerical value, table and figure of this paper, the Lean sources with the files that pin the toolchain and the dependencies, the recorded outputs and the build log are available in release \texttt{v1.0.0} of the companion repository, \url{https://github.com/akashdeepo/market-impact-critical-cost}, under the MIT licence.

\textbf{Funding.} No funding was received for conducting this study.

\textbf{Competing interests.} The authors have no relevant financial or non-financial interests
to disclose.

\textbf{Author contributions.} Conceptualization: A.D.; Methodology: A.D., S.T.R.; Software: A.D.; Formal analysis: A.D., S.T.R.; Validation: S.T.R.; Writing, original draft: A.D.; Writing, review and editing: A.D., S.T.R.; Supervision: S.T.R. Both authors have read and approved the final manuscript.

\textbf{Use of generative AI.} The authors used Claude Code (Anthropic) to assist with literature searches, exploring proof strategies, implementing verification code and Lean formalisation, and revising the manuscript. ChatGPT and OpenAI Codex (OpenAI) were used as supplementary tools for examining mathematical arguments, identifying potential corrections and extensions, and conducting numerical checks. The research questions, mathematical framework, selection and validation of proof strategies, interpretation of results, and final decisions regarding the content of the manuscript were the responsibility of the authors. All AI-assisted outputs incorporated into the article were critically reviewed by the authors, who take full responsibility for the correctness and originality of the work.

\end{document}